\documentclass[aps,pra,reprint,floatfix,superscriptaddress,amsmath,amssymb,nofootinbib,longbibliography]{revtex4-2}
\usepackage{fontspec}
\usepackage{xeCJK}
\IfFontExistsTF{Latin Modern Roman}{%
	\setmainfont{Latin Modern Roman}%
}{%
	\setmainfont[BoldFont=lmroman10-bold.otf,ItalicFont=lmroman10-italic.otf,BoldItalicFont=lmroman10-bolditalic.otf]{lmroman10-regular.otf}%
}
\IfFileExists{fonts/FandolSong-Regular.otf}{%
	\setCJKmainfont[Path=fonts/,BoldFont=FandolSong-Bold.otf,ItalicFont=FandolKai-Regular.otf]{FandolSong-Regular.otf}
	\setCJKsansfont[Path=fonts/,BoldFont=FandolHei-Bold.otf]{FandolHei-Regular.otf}
	\setCJKmonofont[Path=fonts/]{FandolSong-Regular.otf}%
}{%
	\setCJKmainfont[BoldFont=FandolSong-Bold.otf,ItalicFont=FandolKai-Regular.otf]{FandolSong-Regular.otf}
	\setCJKsansfont[BoldFont=FandolHei-Bold.otf]{FandolHei-Regular.otf}
	\setCJKmonofont{FandolSong-Regular.otf}%
}
\xeCJKsetup{PunctStyle=quanjiao}
\usepackage{graphicx,bm,microtype,needspace}
\usepackage{empheq}
\usepackage{xcolor}
\usepackage[colorlinks=true,allcolors=blue]{hyperref}
\graphicspath{{figures/}}
\newcommand{\Tr}{\operatorname{Tr}}

\newcommand{\ii}{\mathrm i}
\newcommand{\geff}{\gamma_{\mathrm{eff}}}

\begin{document}
	\title{Saturation of Critical Metrological Gain at Low Detection Efficiency}
	\author{Yingjie Fan}
	\author{Wenkui Ding}
	\author{Xiaoguang Wang}
	\affiliation{Zhejiang Key Laboratory of Quantum State Control and Optical Field Manipulation, Department of Physics, Zhejiang Sci-Tech University, 310018 Hangzhou, China}
	
	\author{Y-M. Du}
	\email{ymdu@gscaep.ac.cn}
	\affiliation{Graduate School of China Academy of Engineering Physics, Beijing 100193, China}
	
	\providecommand{\Tr}{\operatorname{Tr}}
	\providecommand{\ii}{\mathrm i}
	\providecommand{\geff}{\gamma_{\mathrm{eff}}}
	
	\begin{abstract}
		Near criticality, driven-dissipative quantum sensors relax
		more slowly and can respond more strongly to small parameter changes.
		This enhanced response can be probed by continuously monitoring
		quantum jumps in the dissipation channels.
		At low detection efficiency, however, most quantum jumps go undetected, raising the
		question of whether criticality can still accelerate information gain.
		To address this question, we study a driven-dissipative bosonic mode near its critical point.
		From the probability distribution of the continuous measurement record, we determine how the accumulation of Fisher information depends on the detection efficiency $\eta$.
		We find that as long as the detection efficiency $\eta$ is well
		above a threshold $\eta_{\mathrm c}$, the long-time average growth rate
		of Fisher information varies only weakly with $\eta$ after an
		initial rapid rise, forming an approximate plateau at a finite
		fraction of its perfect-detection value even for $\eta\ll1$.
		Especially, in the limit of low effective temperature, this fraction approaches unity.
		The threshold scales as $\eta_{\mathrm c}\sim\tau_{\mathrm c}^{-2}$,
		where $\tau_{\mathrm c}$ is the critical slowing-down time.
		We refer to the emergence of this plateau as saturation of the critical metrological gain.
		Remarkably, we further find that continuous monitoring at low detection efficiency can yield more Fisher information per unit time than an optimized protocol employing ideal final-state measurements near the critical point.
		These results provide a theoretical basis for exploiting critical enhancement in dissipative quantum sensors with limited detection efficiency.
	\end{abstract}
	
	\maketitle
	\raggedbottom
	
	\section{Introduction}
	
	Continuous monitoring based on weak measurements provides a framework for inferring unknown system parameters from real-time measurement records of the system's output channels, and continuous photon counting extracts this information by recording individual detection events and their arrival times~\cite{Gammelmark2013,Kiilerich2014,Gammelmark2014,Radaelli2026,Yang2023}.
	Operating a sensor near a quantum critical point can enhance its response to changes in quantities such as a frequency or an external field, offering a route to more sensitive estimation~\cite{Zanardi2008,Garbe2020,Gyhm2026,Rams2018,Garbe2022}.
	In this regime, critical slowing down shapes the fluctuations and temporal correlations of the output photon counts~\cite{Hassler2023}, which in turn affect how parameter information accumulates in the record~\cite{Radaelli2023}.
	Parametrically driven dissipative resonators provide a prototypical platform for studying critical sensing, and frequency-estimation schemes based on these resonators have been studied theoretically~\cite{DiCandia2023,Alushi2025,Blinova2026,AlbarelliGenoni2026} and investigated experimentally with superconducting parametric resonators~\cite{Beaulieu2025}.
	
	Previous studies have shown that continuous monitoring can extract enhanced parameter information from the output of a critical system, with the attainable gain depending on both the system dynamics and the measurement scheme~\cite{Zhang2026,Ilias2022,ZhangKerr2026}.
	For continuous photon counting with perfect detection, numerical simulations have characterized how the Fisher information of the measurement record scales with observation time and effective system size near criticality~\cite{Ilias2022}.
	With imperfect detection, however, the record contains only a fraction of the output events.
	It therefore remains to be clarified to what extent the critically enhanced parameter response translates into accessible parameter information when events are missed, and what detection efficiency is required to fully exploit this enhancement.
	
	To address these questions, we consider a parametrically driven dissipative bosonic mode near criticality.
	We use two-channel photon counting to estimate a shift in the mode frequency by recording particle losses and gains separately.
	Together, these channels induce the same unconditional dynamics as a thermal bath at an effective temperature set by the gain and loss rates.
	We derive bounds on the Fisher information in the full measurement record at finite detection efficiency~\cite{Stein2014,Escher2011} and compare them with quantum trajectory simulations.
	
	We find that the critical metrological gain can saturate even
	when most quantum jumps go undetected.
	As the detection efficiency increases, the long-time average
	growth rate of Fisher information first rises rapidly and then
	varies only weakly, forming an approximate plateau.
	As the sensor approaches the critical point, the detection
	efficiency needed to reach saturation tends to zero.
	The plateau height is a finite fraction of the rate under
	perfect detection.
	This fraction depends on the effective temperature and
	approaches unity in the low-temperature limit.
	Even at low detection efficiency, continuous monitoring can
	yield more Fisher information per unit time than an optimized
	protocol using ideal final-state measurements at the same
	operating point.
	
	This paper is organized as follows.
	In Sec.~II, we derive lower and upper bounds on the Fisher information of the measurement record under imperfect detection.
	In Sec.~III, we introduce the model and show how critical slowing down affects photon-counting statistics.
	In Sec.~IV, we identify the conditions for saturation of the critical metrological gain and compare continuous monitoring with an optimized single-time measurement protocol.
	We summarize our results and discuss their experimental implications in Sec.~V.
	
	\section{Fisher information of the measurement record under imperfect detection}
	
	Consider an open quantum system with a Hamiltonian $H_\theta$ that depends on the parameter $\theta$ to be estimated.
	In the quantum trajectory description, a quantum jump is a discrete update of the system state at a random time.
	The system has several distinguishable jump channels, with jump operator $L_k$ for channel $k$.
	Throughout this work, we set $\hbar=k_{\mathrm B}=1$.
	The unconditional state $\rho$ obeys the multichannel
	Lindblad master equation~\cite{Lindblad1976,Gorini1976}
	\begin{equation}
		\dot\rho=\mathcal L_\theta\rho=-\ii[H_\theta,\rho]+\sum_k\mathcal D[L_k]\rho,
		\label{eq:lindblad-general}
	\end{equation}
	where $\mathcal D[L]\rho=L\rho L^\dagger-\{L^\dagger L,\rho\}/2$.
	
	The unconditional master equation accounts for all quantum jumps. A detection event occurs when a detector registers the output signal associated with a quantum jump.
	A jump in channel $k$ is described by $\mathcal J_k\rho=L_k\rho L_k^\dagger$ and is recorded with probability $\eta_k$.
	We write the detection efficiencies as $\eta=(\eta_1,\eta_2,\ldots)$, where each $\eta_k$ is a known, $\theta$-independent constant satisfying $0\leq\eta_k\leq1$.
	The jump superoperators for recorded and missed jumps are thus~\cite{Radaelli2026}
	\begin{equation}
		\begin{aligned}
			\mathcal J_k^{\mathrm{obs}}\rho&=\eta_kL_k\rho L_k^\dagger,\\
			\mathcal J_k^{\mathrm{miss}}\rho&=(1-\eta_k)L_k\rho L_k^\dagger.
		\end{aligned}
		\label{eq:jump-observed}
	\end{equation}
	For $\eta_k=1$, every jump in channel $k$ is recorded, whereas for $\eta_k<1$, missed jumps still contribute to the unconditional evolution in Eq.~\eqref{eq:lindblad-general}.
	
	Because some jumps go undetected, the absence of counts does not rule out a physical jump.
	Thus, during any interval with no counts, the unnormalized conditional state evolves under $\mathcal L_{\mathrm{nc}}^{(\eta)}=\mathcal L_\theta-\sum_k\mathcal J_k^{\mathrm{obs}}$, which retains the contribution of missed jumps.
	Let $\rho_{\mathrm c}(t)$ denote the normalized state conditioned on the measurement record before time $t$.
	Combining the state updates for detection and no detection gives the quantum-jump stochastic master equation~\cite{Gardiner1985,Radaelli2026,Dalibard1992,Dum1992,Plenio1998,Bouten2007}
	\begin{equation}
		\begin{aligned}
			d\rho_{\mathrm c}={}&\mathcal L_\theta\rho_{\mathrm c}\,dt
			+\sum_k\left[\frac{L_k\rho_{\mathrm c}L_k^\dagger}
			{\operatorname{Tr}(L_k^\dagger L_k\rho_{\mathrm c})}-\rho_{\mathrm c}\right]\\
			&\times[dN_k(t)-\lambda_k(t)dt].
		\end{aligned}
		\label{eq:sme-general}
	\end{equation}
	Here $N_k(t)$ is the cumulative count in channel $k$ up to time $t$.
	The increment $dN_k(t)$ is $1$ if a detection event occurs in channel $k$ during $[t,t+dt)$ and $0$ otherwise.
	Given the measurement record $\mathcal R_{t^-}$ before time $t$, the conditional mean of this increment is $\mathbb E[dN_k(t)\mid\mathcal R_{t^-}]=\lambda_k(t)dt$.
	The conditional counting intensity is $\lambda_k(t)=\operatorname{Tr}[\mathcal J_k^{\mathrm{obs}}\rho_{\mathrm c}(t)]=\eta_k\operatorname{Tr}[L_k^\dagger L_k\rho_{\mathrm c}(t)]$ and thus depends on the preceding measurement record.
	
	To retain information about both the detection events and the intervals with no counts, we specify the full measurement record over a fixed observation time $T$ by the waiting times and channel labels~\cite{Radaelli2024,Srinivas1981}
	\begin{equation}
		\mathcal R_T=\bigl(\{(\tau_j,k_j)\}_{j=1}^{N_T},\tau_{\mathrm{tail}}\bigr).
		\label{eq:record}
	\end{equation}
	Here $N_T=\sum_kN_k(T)$ is the total count, $j=1,\ldots,N_T$ indexes the detection events in chronological order, $k_j$ labels the channel of the $j$th detection event, and the waiting time $\tau_j$ is measured from the previous detection, or from the start of observation for the first detection.
	The final waiting time $\tau_{\mathrm{tail}}$ extends from the last detection to the end of observation, so that $\sum_{j=1}^{N_T}\tau_j+\tau_{\mathrm{tail}}=T$, with $\tau_{\mathrm{tail}}=T$ if no counts are recorded.
	
	The probability density of the measurement record is the product
	of the conditional counting intensities just before the respective
	detection events and an exponential factor accounting for all
	intervals with no counts, including the interval from
	the last detection to the end of the observation,
	\begin{equation}
		\begin{aligned}
			P_\theta^{(\eta)}(\mathcal R_T)
			&=\prod_{j=1}^{N_T}\lambda_{k_j}(t_j^-)\\
			&\quad\times\exp\!\left[-\int_0^T\sum_k\lambda_k(t)\,dt\right].
		\end{aligned}
		\label{eq:record-likelihood}
	\end{equation}
	Here $t_j=\sum_{i=1}^j\tau_i$ is the time of the $j$th detection
	event, and $t_j^-$ denotes the instant just before it.
	
	To quantify the sensitivity of the probability density
	of the measurement record to the unknown parameter $\theta$,
	we introduce the Fisher information.
	We obtain it by differentiating
	the log likelihood with respect to $\theta$
	at fixed measurement record and averaging the square of
	this derivative~\cite{Radaelli2023,Radaelli2026}
	\begin{equation}
		\begin{aligned}
			F_{\mathrm{rec}}^{(\eta)}(T)
			&=\mathbb E_\eta\!\left[
			(\partial_\theta\ln P_\theta^{(\eta)})^2
			\right]\\
			&=\int_0^T\!dt\;\mathbb E_\eta\!\left[
			\sum_k\frac{(\partial_\theta\lambda_k)^2}{\lambda_k}
			\right].
		\end{aligned}
		\label{eq:record-fi}
	\end{equation}
	Here $\mathbb E_\eta$ denotes the average over full measurement
	records at detection efficiencies $\eta$, and the sum is
	restricted to channels with nonzero intensity.
	To compare how much information is acquired per unit time at
	different detection efficiencies, we define the time-averaged
	Fisher information growth rate
	$\overline R_F^{(\eta)}(T)=F_{\mathrm{rec}}^{(\eta)}(T)/T$.
	
	By the Cauchy--Schwarz inequality, any statistic $Z$ with finite, nonzero variance yields the following lower bound on the Fisher information of the measurement record~\cite{Stein2014}
	\begin{equation}
		F_{\mathrm{rec}}^{(\eta)}(T)
		\geq
		\frac{[\partial_\theta\mathbb E_\eta Z]^2}
		{\operatorname{Var}_\eta Z}
		\equiv L^{(\eta)}(T).
		\label{eq:lowerfinite}
	\end{equation}
	Here $Z=Z(\mathcal R_T)$ can be any real-valued function of the full measurement record, provided that the function is held fixed when differentiating with respect to $\theta$.
	For the model introduced in Sec.~III, we construct a statistic
	$Z$ such that the ratio of the lower bound to the upper bound
	approaches unity in the joint limit $s\to0^+$ and $T\to\infty$
	at fixed nonzero detection efficiency.
	Here \(s\) measures the distance from criticality.
	The two bounds then determine the asymptotic form of the
	Fisher information of the measurement record.
	
	The upper bound instead starts from the branch states associated with the same measurement record.
	With imperfect detection, the same record may arise from different missed-jump histories $\mathcal H$.
	Once $\mathcal R_T$ and $\mathcal H$ are specified, each time step contains either no physical jump, a recorded jump, or a missed jump.
	From Eq.~\eqref{eq:jump-observed}, a recorded jump in channel $k$ is represented by the single-step operator $M_k^{\mathrm{obs}}=\sqrt{\eta_k\,dt}\,L_k$, and a missed jump by $M_k^{\mathrm{miss}}=\sqrt{(1-\eta_k)\,dt}\,L_k$.
	If no physical jump occurs, Eq.~\eqref{eq:lindblad-general} gives $M_0=I-(\ii H_\theta+\tfrac12\sum_k L_k^\dagger L_k)dt$.
	Applying the single-step operators in chronological order to a purification $|\Psi_0\rangle$ of the initial state gives the unnormalized branch state $|\psi_{\mathcal R_T,\mathcal H}\rangle=M_{\nu_m}\cdots M_{\nu_1}|\Psi_0\rangle$ for that complete history, where $m$ is the number of time steps and $\nu_j$ labels the branch at step $j$.
	The probability of a given measurement record is the sum of the squared norms of the corresponding branch states.
	In the continuous-time limit, we retain the notation $|\psi_{\mathcal R_T,\mathcal H}\rangle$ for the corresponding branch state, whose squared norm gives the joint probability density of the complete history.
	The probability density of the measurement record is therefore $P_\theta^{(\eta)}(\mathcal R_T)=\sum_{\mathcal H}\|\psi_{\mathcal R_T,\mathcal H}\|^2$, where the sum includes integration over the missed jump times.
	Applying a unitary transformation to this set of branch states yields new branch states $|\widetilde\psi_{\mathcal R_T,\mathcal H}\rangle$.
	Since this transformation preserves the sum of the squared norms of the branch states, the probability density of the measurement record remains unchanged.
	Applying the Cauchy--Schwarz inequality to the parameter derivative of this density gives an upper bound on the Fisher information.
	In terms of the transformed branch states, the bound reads~\cite{Escher2011}
	\begin{equation}
		F_{\mathrm{rec}}^{(\eta)}(T)
		\leq
		4\int d\mathcal R_T
		\sum_{\mathcal H}
		\langle\widetilde\psi'_{\mathcal R_T,\mathcal H}
		|\widetilde\psi'_{\mathcal R_T,\mathcal H}\rangle
		\equiv U^{(\eta)}(T).
		\label{eq:upperfinite}
	\end{equation}
	The prime denotes differentiation with respect to $\theta$
	at the chosen operating point.
	For the model introduced in Sec.~III, we evaluate both bounds using the time-dependent mean occupation and pair coherence obtained in Appendix~\ref{app:moments}.
	Appendix~\ref{app:bounds} details the construction of the statistic $Z$ for the lower bound, and Appendix~\ref{app:boundsgauge} gives the branch transformation used to optimize the upper bound.
	
	To compare detection efficiencies, we use perfect detection at the same operating point as the reference.
	A measurement record for imperfect detection can be obtained from one for perfect detection by randomly discarding events with probabilities independent of $\theta$, so the Fisher information of the resulting record cannot exceed this reference value.
	
	\section{Critical slowing down and photon-counting statistics in a parametrically driven dissipative bosonic mode}
	
	To examine how critical slowing down affects the measurement
	record, we apply the continuous measurement framework introduced
	in the preceding section to a parametrically driven dissipative
	bosonic mode.
	The frequency shift $\theta$ of the mode is the parameter to be
	estimated, and the system Hamiltonian is
	\begin{equation}
		H_\theta=\omega_\theta a^\dagger a
		+\frac{\epsilon}{2}(a^2+a^{\dagger2}).
		\label{eq:model-hamiltonian}
	\end{equation}
	Here $\omega_\theta=\omega_0+\theta$, with $\omega_0$ the
	reference frequency, $a$ the annihilation operator of the mode,
	and $\epsilon$ the parametric drive strength.
	In this continuous measurement, we use photon counting to
	monitor the loss and gain channels separately.
	The corresponding jump operators are
	\begin{align}
		L_1 &= \sqrt{2\Gamma(1+n_1)}\,a,
		\label{eq:model-jumps}\\
		L_2 &= \sqrt{2\Gamma n_2}\,a^\dagger .
		\label{eq:model-jumps-L2}
	\end{align}
	Here $\Gamma$ sets the dissipation rate scale, and $n_1,n_2\geq0$
	determine the transition rates in the loss and gain channels,
	respectively.
	We assume that the frequency shift $\theta$ enters
	the system dynamics only through the Hamiltonian term
	$\omega_\theta a^\dagger a$~\cite{Alushi2024,Gardiner1985}
	and that the effective damping rate
	$\gamma_{\mathrm{eff}}=\Gamma(1+n_1-n_2)$ is positive.
	When differentiating with respect to $\theta$, we hold
	the drive strength $\epsilon$ and the dissipation parameters
	$\Gamma$, $n_1$, and $n_2$ fixed.
	The initial state is the $\theta$-independent
	undriven thermal steady state, with mean occupation
	$n_{\mathrm{eff}}=n_2/(1+n_1-n_2)$.
	At the chosen operating point, we define the effective
	bath temperature $T_{\mathrm{eff}}$ by equating this mean
	occupation to the Bose--Einstein occupation at frequency
	$\omega_\theta$,
	\begin{equation}
		n_{\mathrm{eff}}
		=\frac{1}{e^{\omega_\theta/T_{\mathrm{eff}}}-1}.
	\end{equation}
	
	Criticality in parametrically driven dissipative resonators has been studied previously~\cite{DiCandia2023}.
	Here we determine the critical drive strength from the steady-state mean occupation.
	Solving the closed equations for the mean occupation and the pair coherence $\langle a^2\rangle$ (Appendix~\ref{app:moments}) gives the steady-state mean occupation on the stable side,
	\begin{equation}
		n_{\mathrm{ss}}=n_{\mathrm{eff}}+
		\frac{(2n_{\mathrm{eff}}+1)\epsilon^2}
		{2(\omega_\theta^2+\gamma_{\mathrm{eff}}^2-\epsilon^2)}.
		\label{eq:steady-occupation}
	\end{equation}
	As the drive strength increases, the denominator in Eq.~\eqref{eq:steady-occupation} decreases, and the steady-state mean occupation diverges as the denominator approaches zero from above.
	The critical drive strength at which the denominator vanishes is
	\begin{equation}
		\epsilon_{\mathrm c}
		=\sqrt{\omega_\theta^2+\gamma_{\mathrm{eff}}^2}.
		\label{eq:critical-drive}
	\end{equation}
	For a given mode frequency $\omega_\theta>0$, we
	select different operating points by varying the drive
	strength $\epsilon$ within the stable range
	$\omega_\theta<\epsilon<\epsilon_{\mathrm c}$
	and quantify the distance from criticality by
	$s=(\epsilon_{\mathrm c}-\epsilon)/
	(\epsilon_{\mathrm c}-\omega_\theta)$.
	
	The steady-state mean occupation locates the critical point, while the decay rates of the same closed equations determine how the system relaxes near it.
	The slow decay rate is
	\begin{equation}
		r_{\mathrm s}=2\gamma_{\mathrm{eff}}
		-2\sqrt{\epsilon^2-\omega_\theta^2},
		\label{eq:relaxation}
	\end{equation}
	and the fast decay rate is
	\begin{equation}
		r_{\mathrm f}=2\gamma_{\mathrm{eff}}
		+2\sqrt{\epsilon^2-\omega_\theta^2}.
		\label{eq:relaxation-fast}
	\end{equation}
	As $s\to0$, $r_{\mathrm f}$ remains finite, whereas $r_{\mathrm s}\propto s$ vanishes.
	The critical slowing-down time $\tau_{\mathrm c}=r_{\mathrm s}^{-1}\propto s^{-1}$ therefore increases as the critical point is approached.
	This timescale is set by the unconditional dynamics and is independent of the detection efficiency.
	
	The same slowing-down time appears in both the mean counting intensity and the two-time count correlations.
	Let $n(t)=\operatorname{Tr}[\hat n\rho(t)]$, where $\hat n=a^\dagger a$ is the occupation-number operator.
	Averaging the conditional counting intensity $\lambda_k(t)$ defined in Sec.~II over the measurement records and summing over the two channels gives the total mean counting intensity
	\begin{equation}
		\begin{aligned}
			\bar\lambda_\Sigma^{(\eta)}(t)
			&=\sum_{k=1}^{2}\mathbb E_\eta[\lambda_k(t)]\\
			&=2\Gamma\bigl[\eta_1(1+n_1)n(t)+\eta_2n_2(n(t)+1)\bigr].
		\end{aligned}
		\label{eq:output-rate}
	\end{equation}
	The slow relaxation of $n(t)$ is thus directly reflected in the mean counting intensity.
	Near criticality and for $t\gg r_{\mathrm f}^{-1}$, the closed equations of motion~\cite{Barthel2022} give the change in intensity relative to its initial value
	\begin{equation}
		\bar\lambda_\Sigma^{(\eta)}(t)
		-\bar\lambda_\Sigma^{(\eta)}(0)
		\propto\tau_{\mathrm c}(1-e^{-t/\tau_{\mathrm c}}).
		\label{eq:output-slow}
	\end{equation}
	This change grows approximately linearly with $t$ for $r_{\mathrm f}^{-1}\ll t\ll\tau_{\mathrm c}$ and approaches a steady-state value proportional to $\tau_{\mathrm c}$ for $t\gg\tau_{\mathrm c}$.
	The mean counting intensity describes the counting rate at a single time, whereas correlations between counts at different times are characterized by the connected correlation of the count increments.
	Let $N_t=N_1(t)+N_2(t)$, where $N_k(t)$ is the cumulative count in channel $k$ up to time $t$.
	For $t>u$, we define the two-time count correlation $C_{NN}^{(\eta)}(t,u)=\operatorname{Cov}_\eta[dN_t,dN_u]/(dt\,du)$.
	For $u\gg r_{\mathrm f}^{-1}$, its leading contribution near criticality is (see Appendix~\ref{app:bounds})
	\begin{equation}
		C_{NN}^{(\eta)}(t,u)
		\simeq 2\bigl[\bar\lambda_\Sigma^{(\eta)}(u)
		-\bar\lambda_\Sigma^{(\eta)}(0)\bigr]^2
		\times e^{-(t-u)/\tau_{\mathrm c}}.
		\label{eq:count-correlation-slow}
	\end{equation}
	The exponential factor shows that count correlations decay on the timescale $\tau_{\mathrm c}$ as the time separation $t-u$ increases.
	Within this approximation, missed detections change the amplitude of the correlations but not their decay time.
	
	\begin{figure*}[t]
		\centering
		\includegraphics[width=0.485\textwidth]{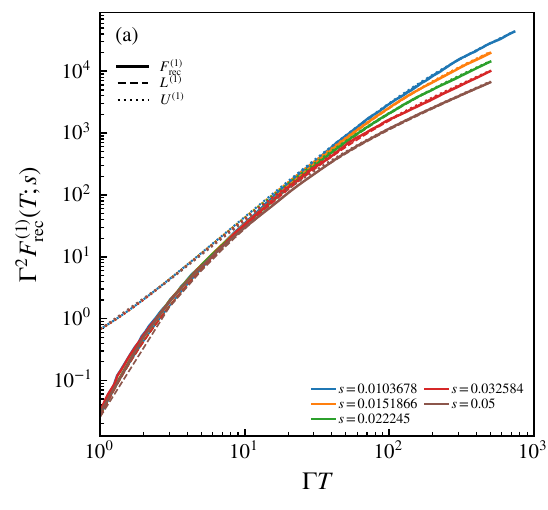}
		\hfill
		\includegraphics[width=0.485\textwidth]{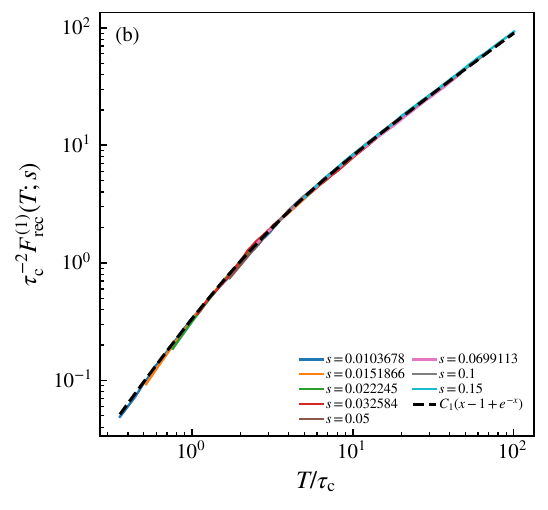}
		\caption{Fisher information of the measurement record and its slow-mode scaling under perfect detection.
			(a) Fisher information and finite-time bounds at five near-critical operating points ($\Gamma T\geq1$).
			(b) Scaling collapse of the Fisher information at eight operating points in the slow-mode-dominated regime.
			Solid lines in both panels show quantum-trajectory estimates. The black dashed line in (b) shows the scaling function from Eq.~\eqref{eq:slow-frec}, with $x=T/\tau_{\mathrm c}$.
			The parameters are $\omega_\theta/\Gamma=1$, $n_1=0.15$, $n_2=0.05$, and $\eta_1=\eta_2=1$.}
		\label{fig:combined_bounds_rate}
	\end{figure*}
	
	\section{Information acquisition near criticality}
	
	\subsection{Bounds on the Fisher information of the measurement record at finite detection efficiency}
	
	To make the dependence of the conditional state on the detection
	efficiencies explicit, we denote it by $\rho_{\mathrm c}^{(\eta)}(t)$
	and define the conditional mean occupation as
	$n_{\mathrm c}^{(\eta)}(t)=
	\operatorname{Tr}[\hat n\rho_{\mathrm c}^{(\eta)}(t)]$.
	Substituting the jump operators in Eqs.~\eqref{eq:model-jumps}
	and~\eqref{eq:model-jumps-L2} into Eq.~\eqref{eq:record-fi}
	gives the Fisher information of the two-channel measurement
	record (see Appendix~\ref{app:bounds})
	\begin{equation}
		\begin{aligned}[b]
			F_{\mathrm{rec}}^{(\eta)}(T)
			={}&2\Gamma\int_0^T\!dt\;
			\mathbb E_{\eta}\!\left[
			\bigl(\partial_\theta n_{\mathrm c}^{(\eta)}\bigr)^2\right.\\
			&\left.\times\left(
			\frac{\eta_1(1+n_1)}{n_{\mathrm c}^{(\eta)}}
			+\frac{\eta_2n_2}{n_{\mathrm c}^{(\eta)}+1}
			\right)\right].
		\end{aligned}
		\label{eq:fi-two-channel-eta}
	\end{equation}
	Hereafter, we set $\eta_1=\eta_2=\eta$, with $0<\eta\leq1$.
	
	Both $n_{\mathrm c}^{(\eta)}(t)$ and its derivative
	$\partial_\theta n_{\mathrm c}^{(\eta)}(t)$ depend on the
	preceding measurement record, making the average in
	Eq.~\eqref{eq:fi-two-channel-eta} difficult to evaluate analytically.
	We therefore use the bounds in Eqs.~\eqref{eq:lowerfinite}
	and~\eqref{eq:upperfinite}.
	For the lower bound, we construct $Z$ from weighted counts
	in the two channels, with the weights determined at the chosen
	operating point and held fixed when differentiating with
	respect to $\theta$.
	For the upper bound, we optimize over branch transformations
	that preserve the probability density of the measurement record.
	To determine when the two bounds yield the same approximation
	to the Fisher information, we retain their relative corrections.
	Near criticality, for $T\geq r_{\mathrm f}^{-1}$, we obtain
	\begin{equation}
		\begin{aligned}[b]
			L^{(\eta)}(T;s)
			&\geq C_\eta\!\left[1-O\!\left(
			\frac{1}{r_{\mathrm f}\tau_{\mathrm c}}
			\!+\!\frac{1}{\eta r_{\mathrm f}T}
			\!+\!\frac{1}{\eta(r_{\mathrm f}\tau_{\mathrm c})^2}
			\right)\right]\\
			&\quad\times\tau_{\mathrm c}^2
			\left(\frac{T}{\tau_{\mathrm c}}-1+e^{-T/\tau_{\mathrm c}}\right),
		\end{aligned}
		\label{eq:eta-weighted-lower-main}
	\end{equation}
	\begin{equation}
		\begin{aligned}[b]
			U^{(\eta)}(T;s)
			&=C_\eta\left[1+O\!\left(
			\frac{1}{r_{\mathrm f}\tau_{\mathrm c}}
			+\frac{1}{r_{\mathrm f}T}
			\right)\right]\\
			&\quad\times\tau_{\mathrm c}^2
			\left(\frac{T}{\tau_{\mathrm c}}-1+e^{-T/\tau_{\mathrm c}}\right),
		\end{aligned}
		\label{eq:eta-upper-main}
	\end{equation}
	where
	\begin{equation}
		C_\eta
		=\frac{\omega_\theta^2}{\gamma_{\mathrm{eff}}^2}
		\frac{\omega_\theta^2+\gamma_{\mathrm{eff}}^2}
		{\omega_\theta^2+\gamma_{\mathrm{eff}}^2
			-\eta\gamma_{\mathrm{eff}}^2[1-(2n_{\mathrm{eff}}+1)^{-2}]}.
		\label{eq:CFI}
	\end{equation}
	Appendix~\ref{app:bounds} derives the lower bound in
	Eq.~\eqref{eq:eta-weighted-lower-main}, including its
	relative corrections.
	Appendix~\ref{app:boundsgauge} derives the upper bound,
	and Appendix~\ref{app:boundsasymptotic} gives its relative
	corrections in Eq.~\eqref{eq:eta-upper-main}.
	
	As $s\to0^+$, $r_{\mathrm f}\tau_{\mathrm c}\to\infty$,
	so the relative correction $1/(r_{\mathrm f}\tau_{\mathrm c})$
	vanishes in both bounds.
	The time-dependent correction in Eq.~\eqref{eq:eta-weighted-lower-main}
	becomes negligible when $\eta T\gg r_{\mathrm f}^{-1}$.
	Lower detection efficiencies therefore require longer observation
	times to suppress this correction.
	At fixed $s$ and $\eta$, however, increasing $T$ does not reduce
	the correction proportional to $1/[\eta(r_{\mathrm f}\tau_{\mathrm c})^2]$.
	
	To determine when this last correction is negligible, we first
	take $T\to\infty$ at fixed $s>0$ and $0<\eta\leq1$.
	As detailed in Appendix~\ref{app:bounds}, we then expand
	the resulting lower bound near criticality, where
	$r_{\mathrm s}/r_{\mathrm f}\ll1$, and obtain
	\begin{widetext}
		\begin{equation}
			\lim_{T\to\infty}\frac{L^{(\eta)}(T;s)}{T}
			=\frac{\omega_\theta^2}{\gamma_{\mathrm{eff}}^2}
			\frac{(\omega_\theta^2+\gamma_{\mathrm{eff}}^2)\tau_{\mathrm c}}
			{\omega_\theta^2+\gamma_{\mathrm{eff}}^2
				-\eta\gamma_{\mathrm{eff}}^2[1-(2n_{\mathrm{eff}}+1)^{-2}]
				+\dfrac{1}{4\eta(2n_{\mathrm{eff}}+1)^2\tau_{\mathrm c}^2}}
			\left[1+O\!\left(\frac{1}{r_{\mathrm f}\tau_{\mathrm c}}\right)\right].
			\label{eq:eta-lower-coefficient}
		\end{equation}
	\end{widetext}
	For $\eta\ll1$, the last term in the denominator of
	Eq.~\eqref{eq:eta-lower-coefficient} is negligible when
	$\eta\gg\eta_{\mathrm c}(s)$, where the characteristic
	detection efficiency is
	\begin{equation}
		\eta_{\mathrm c}(s)\simeq
		\frac{1}{4(2n_{\mathrm{eff}}+1)^2
			(\omega_\theta^2+\gamma_{\mathrm{eff}}^2)\tau_{\mathrm c}^2}
		\propto s^2.
		\label{eq:eta-c-scaling}
	\end{equation}
	We call the regime $\eta\ll\eta_{\mathrm c}(s)$ the
	low-efficiency window.
	The characteristic detection efficiency scales as
	$\tau_{\mathrm c}^{-2}$, with a prefactor that depends on
	the effective temperature.
	Sufficiently close to criticality, the condition
	$\eta\gg\eta_{\mathrm c}(s)$ can therefore be satisfied
	even when $\eta\ll1$.
	
	\subsection{Fisher information of the measurement record outside the low-efficiency window}
	
	For $\eta\gg\eta_{\mathrm c}(s)$ and $\eta r_{\mathrm f}T\gg1$,
	both relative corrections proportional to $1/\eta$ in the lower
	bound are negligible [Eqs.~\eqref{eq:eta-weighted-lower-main}
	and~\eqref{eq:eta-c-scaling}].
	At fixed nonzero detection efficiency, both conditions hold
	in the joint limit $s\to0^+$ and $T\to\infty$.
	Since $r_{\mathrm f}\tau_{\mathrm c}$ also diverges, all relative
	corrections in Eqs.~\eqref{eq:eta-weighted-lower-main}
	and~\eqref{eq:eta-upper-main} vanish, so the ratio of the lower
	bound to the upper bound approaches unity.
	It then follows from $L^{(\eta)}(T;s)\leq F_{\mathrm{rec}}^{(\eta)}(T;s)
	\leq U^{(\eta)}(T;s)$ that
	\begin{equation}
		F_{\mathrm{rec}}^{(\eta)}(T;s)
		\simeq C_\eta\tau_{\mathrm c}^{2}
		\left(\frac{T}{\tau_{\mathrm c}}-1+e^{-T/\tau_{\mathrm c}}\right).
		\label{eq:slow-frec}
	\end{equation}
	
	In this joint limit, both $T$ and $\tau_{\mathrm c}$ diverge.
	Since $T/\tau_{\mathrm c}=r_{\mathrm s}T$ and
	$r_{\mathrm s}\propto s$, we have
	$T/\tau_{\mathrm c}\to0$ for $sT\to0$ and
	$T/\tau_{\mathrm c}\to\infty$ for $sT\to\infty$.
	Expanding the time-dependent factor in Eq.~\eqref{eq:slow-frec}
	in these two limits gives
	\begin{empheq}[left={F_{\mathrm{rec}}^{(\eta)}(T;s)\simeq\empheqlbrace}]{alignat=2}
		&\dfrac{C_\eta}{2}T^2, &\qquad& r_{\mathrm f}^{-1}\ll T\ll\tau_{\mathrm c},
		\label{eq:time-middle}\\[5pt]
		&C_\eta\tau_{\mathrm c}T, && T\gg\tau_{\mathrm c}.
		\label{eq:time-long}
	\end{empheq}
	Appendix~\ref{app:boundsasymptotic} establishes the relative
	error bounds for Eqs.~\eqref{eq:slow-frec}--\eqref{eq:time-long}.
	The Fisher information of the measurement record thus
	crosses over from quadratic to linear growth as the
	observation time becomes comparable to $\tau_{\mathrm c}$.
	In the long-time regime, the time-averaged growth rate
	approaches
	\begin{equation}
		\overline R_F^{(\eta)}(T;s)
		\simeq C_\eta\tau_{\mathrm c}\propto s^{-1}.
		\label{eq:long-rate}
	\end{equation}
	This scaling holds at all effective temperatures.
	Setting $\eta=1$ in Eq.~\eqref{eq:long-rate} gives the
	reference rate $C_1\tau_{\mathrm c}$ for perfect detection
	at the same operating point.
	
	Figure~\ref{fig:combined_bounds_rate}(a) compares the
	finite-time bounds with quantum-trajectory estimates of
	the Fisher information of the measurement record under
	perfect detection.
	At short observation times, the numerical results lie
	closer to the lower bound.
	As the observation time increases, both bounds approach
	the numerical results, consistent with the decrease in
	the time-dependent relative corrections in
	Eqs.~\eqref{eq:eta-weighted-lower-main}
	and~\eqref{eq:eta-upper-main}.
	Figure~\ref{fig:combined_bounds_rate}(b) shows that, when
	$F_{\mathrm{rec}}^{(1)}(T;s)/\tau_{\mathrm c}^2$ is plotted
	against $T/\tau_{\mathrm c}$, the numerical results for
	eight operating points approximately collapse onto the
	analytical curve predicted by Eq.~\eqref{eq:slow-frec}.
	
	At a given operating point, $\tau_{\mathrm c}$ is independent
	of the detection efficiency.
	For $\eta\gg\eta_{\mathrm c}(s)$, Eq.~\eqref{eq:long-rate}
	therefore gives $C_\eta/C_1$ as the fraction of the
	perfect-detection rate retained in the long-time limit.
	Substituting the expression for $C_\eta$ from Eq.~\eqref{eq:CFI},
	we obtain
	\begin{equation}
		\frac{\overline R_F^{(\eta)}}{\overline R_F^{(1)}}\simeq
		\frac{\omega_\theta^2+\gamma_{\mathrm{eff}}^2(2n_{\mathrm{eff}}+1)^{-2}}
		{\omega_\theta^2+\gamma_{\mathrm{eff}}^2-\eta\gamma_{\mathrm{eff}}^2
			[1-(2n_{\mathrm{eff}}+1)^{-2}]}.
		\label{eq:eta-long-ratio-main}
	\end{equation}
	
	\begin{figure*}[!t]
		\centering
		\includegraphics[width=0.33\textwidth]{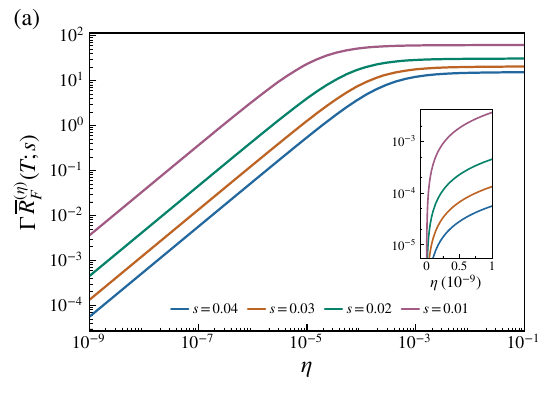}\hfill
		\includegraphics[width=0.33\textwidth]{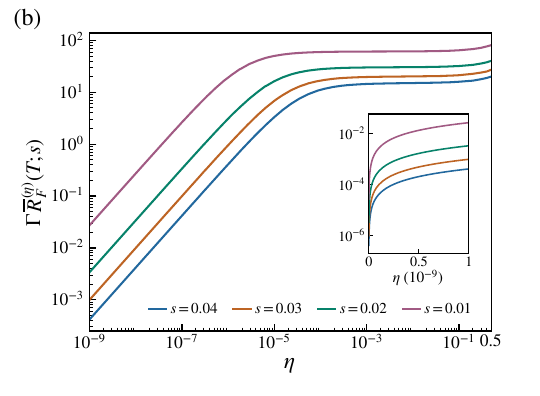}\hfill
		\includegraphics[width=0.33\textwidth]{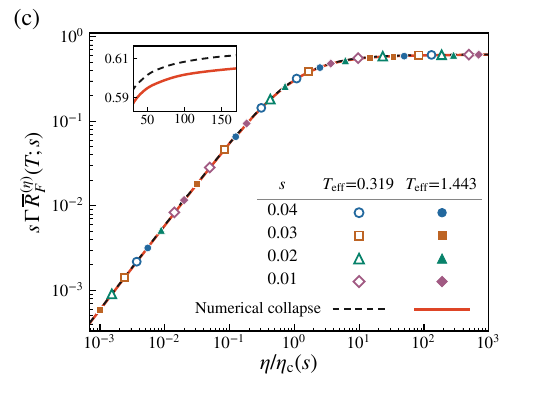}
		\caption{Effect of detection efficiency on the time-averaged
			Fisher information growth rate.
			(a) Dimensionless time-averaged growth rate
			$\Gamma\overline R_F^{(\eta)}(T;s)$ versus $\eta$ for
			$n_1=0.15$, $n_2=0.05$
			($T_{\mathrm{eff}}/\Gamma\simeq0.319$).
			(b) Same as (a) for $n_1=1.2$, $n_2=1.1$
			($T_{\mathrm{eff}}/\Gamma\simeq1.443$).
			The insets in (a) and (b) show the low-efficiency region.
			(c) Scaling collapse of $s\Gamma\overline R_F^{(\eta)}(T;s)$
			versus $\eta/\eta_{\mathrm c}(s)$ at both effective temperatures.
			Symbol shapes distinguish the four operating points.
			Open and filled symbols show the rescaled data from (a) and (b),
			respectively. The dashed black and solid red lines show the
			corresponding numerical collapse curves.
			The inset shows an enlarged view of the plateau.
			In all panels, $\omega_\theta/\Gamma=1$,
			$s=0.04,\,0.03,\,0.02,\,0.01$, and $T=60\tau_{\mathrm c}(s)$.}
		\label{fig:eta-collapse}
	\end{figure*}
	
	Panels (a) and (b) of Fig.~\ref{fig:eta-collapse} show that,
	at both effective temperatures, the time-averaged Fisher
	information growth rate reaches an approximate plateau even
	at low detection efficiency.
	As the operating point approaches criticality, the plateau
	becomes higher and is reached at a lower detection efficiency.
	At the same operating point, the rate begins to level off
	at a lower detection efficiency for the higher effective
	temperature, consistent with Eq.~\eqref{eq:eta-c-scaling}.
	As the detection efficiency increases further, the rate
	changes little at the lower effective temperature but
	continues to rise modestly at the higher one.
	
	In Fig.~\ref{fig:eta-collapse}(c), we plot
	$s\Gamma\overline R_F^{(\eta)}(T;s)$ against
	$\eta/\eta_{\mathrm c}(s)$.
	At each effective temperature, the data for the four
	operating points nearly collapse onto a single curve,
	indicating that $\eta_{\mathrm c}(s)$ sets the efficiency
	scale for the crossover to the plateau.
	The two curves nearly coincide, although the inset shows
	a slightly lower rescaled plateau at the higher effective
	temperature.
	
	As the detection efficiency increases, the time-averaged
	Fisher information growth rate crosses over from a rapid
	rise to an approximate plateau.
	We refer to this behavior as saturation of the critical
	metrological gain.
	At a fixed near-critical operating point, the plateau
	occurs in the long-time limit over the range
	$\eta_{\mathrm c}(s)\ll\eta\ll1$.
	In this regime, the term proportional to $\eta$ in the
	denominator of Eq.~\eqref{eq:eta-long-ratio-main} is negligible.
	The ratio of the plateau height to the perfect-detection
	rate at the same operating point is therefore
	\[
	\frac{\overline R_F^{(\eta)}}{\overline R_F^{(1)}}
	\simeq
	\frac{\omega_\theta^2+
		\gamma_{\mathrm{eff}}^2(2n_{\mathrm{eff}}+1)^{-2}}
	{\omega_\theta^2+\gamma_{\mathrm{eff}}^2}.
	\]
	This fraction is approximately independent of the
	detection efficiency but decreases with increasing
	effective temperature at fixed $\omega_\theta$ and
	$\gamma_{\mathrm{eff}}$.
	Even when most quantum jumps go undetected, the
	time-averaged Fisher information growth rate can reach
	an appreciable fraction of its perfect-detection value.
	
	We now consider the full range $\eta\gg\eta_{\mathrm c}(s)$,
	without requiring $\eta\ll1$.
	For fixed $\omega_\theta$ and $\gamma_{\mathrm{eff}}$,
	the low- and high-temperature limits of the ratio in
	Eq.~\eqref{eq:eta-long-ratio-main} are
	\begin{equation}
		\frac{\overline R_F^{(\eta)}}{\overline R_F^{(1)}}\simeq
		\begin{cases}
			1, & n_{\mathrm{eff}}\ll1,\\[5pt]
			\dfrac{\omega_\theta^2}
			{\omega_\theta^2+(1-\eta)\gamma_{\mathrm{eff}}^2},
			& n_{\mathrm{eff}}\gg1.
		\end{cases}
		\label{eq:eta-temperature-limits}
	\end{equation}
	In the low-temperature limit, the plateau height can nearly
	match the perfect-detection rate at the same operating point
	even for $\eta_{\mathrm c}(s)\ll\eta\ll1$.
	
	In the high-temperature limit, the ratio of the plateau height to the
	perfect-detection rate at the same operating point is approximately
	$\omega_\theta^2/(\omega_\theta^2+\gamma_{\mathrm{eff}}^2)$.
	As $\eta$ increases beyond the plateau regime, the term
	$(1-\eta)\gamma_{\mathrm{eff}}^2$ in the denominator of
	Eq.~\eqref{eq:eta-temperature-limits} decreases.
	The time-averaged growth rate therefore increases but remains
	below the perfect-detection rate for any fixed $0<\eta<1$.
	
	For $\eta_{\mathrm c}(s)\ll\eta\ll1$, the time-averaged growth rate
	approaches the plateau when $T\gg\tau_{\mathrm c}$ and
	$\eta T\gg r_{\mathrm f}^{-1}$.
	Closer to criticality, the plateau can thus be reached at
	a lower detection efficiency [Eq.~\eqref{eq:eta-c-scaling}],
	but a longer observation time is required.
	
	\subsection{Suppression of Fisher information in the low-efficiency window}
	
	For $\eta\ll\eta_{\mathrm c}(s)$, the term proportional to
	$1/\eta$ dominates the denominator of
	Eq.~\eqref{eq:eta-lower-coefficient}.
	As shown in Appendix~\ref{app:boundsasymptotic}, the lower
	bound in the long-time limit is
	\begin{equation}
		L^{(\eta)}(T;s)\simeq
		4(2n_{\mathrm{eff}}+1)^2
		\frac{\omega_\theta^2}{\gamma_{\mathrm{eff}}^2}
		(\omega_\theta^2+\gamma_{\mathrm{eff}}^2)
		\eta\tau_{\mathrm c}^3T.
		\label{eq:eta-low-bound-main}
	\end{equation}
	Because the upper bound contains no corresponding $1/\eta$ term,
	the two bounds alone cannot determine how the Fisher information
	of the measurement record scales in this window.
	
	For both effective temperatures and all four operating points,
	we evaluate the time-averaged Fisher information growth rate
	numerically at $T=60\tau_{\mathrm c}$ using the likelihood
	of the full measurement record.
	Figures~\ref{fig:eta-collapse}(a) and~\ref{fig:eta-collapse}(b),
	together with their insets, show that the rate lies well below
	the plateau in the low-efficiency window and is approximately
	proportional to $\eta$ at very low detection efficiencies.
	Figure~\ref{fig:eta-collapse}(c) further shows that
	$s\Gamma\overline R_F^{(\eta)}$ is approximately proportional
	to $\eta/\eta_{\mathrm c}(s)$ in this window.
	Since $s\propto\tau_{\mathrm c}^{-1}$ and
	$\eta_{\mathrm c}(s)\propto\tau_{\mathrm c}^{-2}$, these
	results support the scaling
	$\overline R_F^{(\eta)}\propto\eta\tau_{\mathrm c}^3$
	suggested by Eq.~\eqref{eq:eta-low-bound-main}.
	For $\eta\ll\eta_{\mathrm c}(s)$ and $T\gg\tau_{\mathrm c}$,
	we therefore expect the Fisher information of the measurement
	record to scale as
	\begin{equation}
		F_{\mathrm{rec}}^{(\eta)}(T;s)\propto\eta\tau_{\mathrm c}^3T.
		\label{eq:low-efficiency-scaling}
	\end{equation}
	
	\subsection{Continuous measurement by photon counting versus conventional single-time measurements}
	
	We now ask whether continuous photon counting, even at low
	detection efficiency, can yield more Fisher information than
	an optimized conventional single-time measurement protocol
	at the same operating point and for the same total time $T$.
	In the latter protocol, each trial starts from the same
	initial state, and the system is measured only at the end
	of an evolution of duration $t$.
	The Fisher information accessible in a single trial is
	bounded from above by the quantum Fisher information $F_Q(t)$
	of the final state.
	Near criticality, for $t\gg r_{\mathrm f}^{-1}$, we obtain
	\begin{equation}
		F_Q(t)\simeq
		2\frac{\omega_\theta^2}{\gamma_{\mathrm{eff}}^2}
		\tau_{\mathrm c}^2
		\left(1-\frac{t/\tau_{\mathrm c}}
		{e^{t/\tau_{\mathrm c}}-1}\right)^2.
		\label{eq:single-round-qfi}
	\end{equation}
	Since the trials are independent, their quantum Fisher
	information is additive.
	Neglecting the time required for measurement and state
	preparation and allowing the number of trials $T/t$ to be
	noninteger, we obtain an upper bound on the total quantum
	Fisher information by maximizing $F_Q(t)/t$ over the
	evolution time per trial,
	\begin{equation}
		F_{Q,\mathrm{tot}}^{\max}(T)
		=T\max_{0<t\leq T}\frac{F_Q(t)}{t}.
		\label{eq:qfi_total_max}
	\end{equation}
	As the operating point approaches criticality, $F_Q(t)/t$
	remains bounded for $t=O(r_{\mathrm f}^{-1})$, whereas
	Eq.~\eqref{eq:single-round-qfi} shows that it grows linearly
	with $t$ for $r_{\mathrm f}^{-1}\ll t\ll\tau_{\mathrm c}$.
	Thus, in the joint limit $s\to0^+$ and $T\to\infty$, the
	optimal evolution time satisfies $t\gg r_{\mathrm f}^{-1}$,
	justifying the use of Eq.~\eqref{eq:single-round-qfi}
	in the optimization.
	Appendix~\ref{app:comparison} derives $F_Q(t)$ and details
	the optimization of the evolution time per trial.
	
	With $x=t/\tau_{\mathrm c}$, the optimization in
	Eq.~\eqref{eq:qfi_total_max} yields the following dimensionless
	coefficient in the long-time limit
	\begin{equation}
		c_*=\max_{x>0}\frac{1}{x}\left(1-\frac{x}{e^x-1}\right)^2
		\simeq0.241148.
		\label{eq:qfi-optimal-coefficient}
	\end{equation}
	For fixed $\eta>0$ and $\eta r_{\mathrm f}T\gg1$, combining
	Eqs.~\eqref{eq:slow-frec} and~\eqref{eq:qfi_total_max} gives
	the near-critical approximation to the information ratio
	\begin{equation}
		\begin{aligned}
			\frac{F_{\mathrm{rec}}^{(\eta)}(T;s)}{F_{Q,\mathrm{tot}}^{\max}(T)}
			&\simeq\frac{\gamma_{\mathrm{eff}}^2C_\eta}{\omega_\theta^2}\\
			&\quad\times\begin{cases}
				1,&r_{\mathrm f}^{-1}\ll T\ll\tau_{\mathrm c}(s),\\[2pt]
				(2c_*)^{-1},&T\gg\tau_{\mathrm c}(s).
			\end{cases}
		\end{aligned}
		\label{eq:comparison-bound}
	\end{equation}
	The long-time result also holds when $\eta$ decreases as
	$s\to0^+$, provided that $\eta\gg\eta_{\mathrm c}(s)$
	and $\eta r_{\mathrm f}T\gg1$.
	
	In the low-temperature limit, the prefactor
	$\gamma_{\mathrm{eff}}^2 C_\eta/\omega_\theta^2$ in
	Eq.~\eqref{eq:comparison-bound} approaches unity.
	The information ratio then approaches unity at intermediate
	times and $(2c_*)^{-1}\simeq2.07$ in the long-time limit.
	At nonzero effective temperature, the prefactor exceeds unity
	for any fixed $\eta>0$.
	As shown in Appendix~\ref{app:comparison}, the near-critical
	approximation to the information ratio increases monotonically
	with $T/\tau_{\mathrm c}$.
	The Fisher information obtained by continuous photon counting
	therefore exceeds the upper bound for the optimized single-time
	measurement protocol from the intermediate-time regime through
	the long-time regime.
	For fixed $\omega_\theta$ and $\gamma_{\mathrm{eff}}$, the
	long-time ratio increases with both effective temperature and
	detection efficiency.
	
	\begin{figure}[!tbp]
		\centering
		\includegraphics[
		trim=5bp 7bp 3bp 8bp,
		clip,
		width=\columnwidth
		]{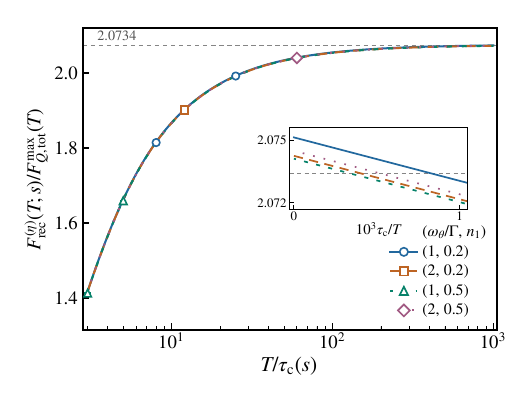}
		\caption{Fisher information ratio $F_{\mathrm{rec}}^{(\eta)}(T;s)/F_{Q,\mathrm{tot}}^{\max}(T)$ versus $T/\tau_{\mathrm c}(s)$ at nonzero effective temperature.
			The curves show the near-critical approximation, and open symbols show numerical results from full measurement records.
			The inset shows the same ratio versus $10^3\tau_{\mathrm c}(s)/T$.
			The gray horizontal dashed line marks the low-temperature long-time limit $(2c_*)^{-1}\simeq2.0734$.
			The parameters are $s=10^{-3}$, $\eta_1=\eta_2=0.01$, and $n_2=0.05$, with $(\omega_\theta/\Gamma,n_1)$ given in the legend.}
		\label{fig:fi_qfi_comparison}
	\end{figure}
	
	Figure~\ref{fig:fi_qfi_comparison} shows that the numerical
	results obtained from full measurement records agree with
	the near-critical approximation for all four parameter sets
	at nonzero effective temperature.
	The inset resolves the differences between the long-time
	ratios, which arise from the prefactor in
	Eq.~\eqref{eq:comparison-bound}.
	
	\section{Conclusions and outlook}
	
	Using a parametrically driven dissipative bosonic mode as an example,
	we have investigated how detection efficiency affects the
	time-averaged growth rate of the Fisher information obtained through
	continuous monitoring.
	We find that in the long-time regime ($T\gg\tau_{\mathrm c}$ and
	$\eta T\gg1$), the asymptotic growth rate of the Fisher information
	first rises rapidly and then varies only weakly as the detection
	efficiency increases.
	The resulting approximate plateau has a height comparable to the
	growth rate under perfect detection.
	The characteristic detection efficiency $\eta_{\mathrm c}$ sets
	the scale for this crossover.
	The emergence of this plateau marks the saturation of the critical
	metrological gain.
	As the system approaches the critical point, the asymptotic Fisher
	information growth rate increases in proportion to the critical
	slowing-down time $\tau_{\mathrm c}$, while the characteristic
	detection efficiency decreases as
	$\eta_{\mathrm c}\propto\tau_{\mathrm c}^{-2}$.
	
	We have also compared how efficiently our continuous monitoring
	scheme and a conventional final-state measurement protocol extract
	information about the parameter of interest.
	We prove that, at the same operating point and for the same total
	time, the Fisher information obtained through continuous monitoring
	exceeds the upper bound for the conventional protocol in all cases
	considered.
	In particular, in the low-temperature limit, the saturated Fisher
	information growth rate under continuous monitoring is approximately
	$2.07$ times the upper bound on the long-time growth rate of the
	optimized conventional protocol.
	
	In practice, the detection efficiency of photon counters is often
	limited~\cite{Haldar2024}.
	Our results show that the characteristic detection efficiency
	decreases as the system approaches the critical point.
	Even with a low-efficiency detector, it may therefore be possible
	to achieve saturation of the critical metrological gain by tuning
	the operating point within the constraints imposed by the available
	observation time.
	This makes saturation particularly relevant to critical sensing
	via continuous microwave photon counting.
	
	Using a specific physical model, we have shown how critical slowing
	down affects the detection efficiency requirements for critical sensing.
	An open question is whether the saturation of critical metrological
	gain at low detection efficiency extends to other critical dissipative
	systems and other forms of continuous measurement.
	A related question is to what extent the scaling relation between
	the characteristic detection efficiency and the critical slowing-down
	time depends on the critical dynamics of the system and the
	measurement scheme.
	
	\section*{acknowledgment}
	This work was supported by the Quantum Science and Technology-National Science and Technology Major Project (Grant No. 2024ZD0301000),  the Science Challenge Project (Grant No. TZ2025017), the Science Foundation of Zhejiang Sci-Tech University (Grants No. 23062088-Y).
	
	\onecolumngrid
	\onecolumngrid
\appendix
% !TeX root = main.tex
% Appendices A--E of the article. Insert after the acknowledgments.
% The main file switches to one column before \input{ap} and back to
% two columns for the common bibliography. Compile the main file.
\begingroup
\setlength{\emergencystretch}{1.4em}
\setlength{\arraycolsep}{3pt}
\setlength{\jot}{2.5pt}
\setlength{\abovedisplayskip}{6pt plus 2pt minus 2pt}
\setlength{\belowdisplayskip}{6pt plus 2pt minus 2pt}
\setlength{\abovedisplayshortskip}{2pt plus 1pt}
\setlength{\belowdisplayshortskip}{4pt plus 2pt minus 1pt}
\newcommand{\ga}{\gamma_{\mathrm{eff}}}
\newcommand{\neff}{n_{\mathrm{eff}}}
\newcommand{\tc}{\tau_{\mathrm c}}
\newcommand{\rs}{r_{\mathrm s}}
\newcommand{\rf}{r_{\mathrm f}}
\newcommand{\ec}{\epsilon_{\mathrm c}}
\newcommand{\om}{\omega_\theta}
\providecommand{\ii}{\mathrm i}
\newcommand{\dd}{d}
\newcommand{\EE}{\mathbb E}
\newcommand{\tr}{\operatorname{Tr}}
\newcommand{\var}{\operatorname{Var}}
\newcommand{\cov}{\operatorname{Cov}}
\newcommand{\FI}{F_{\mathrm{rec}}^{(\eta)}}
\newcommand{\ML}{\mathcal L_\theta}
\newcommand{\MD}{\bm M_\theta}
\newcommand{\ssv}{\mathrm{ss}}
\newcommand{\obs}{\mathrm{obs}}
\newcommand{\miss}{\mathrm{miss}}
\newcommand{\lb}{L^{(\eta)}}
\newcommand{\ub}{U^{(\eta)}}
\newcommand{\etac}{\eta_{\mathrm c}}
\newcommand{\Lsum}{\bar\lambda_\Sigma^{(1)}}
\newcommand{\trans}{^{\mathsf T}}
\newcommand{\omR}{\mathcal R_T}
\newcommand{\vs}{\bm u_{\mathrm s}}

\appendix
\renewcommand{\theHequation}{\Alph{section}.\arabic{equation}}

% ==================== Appendix A ====================
\par\needspace{9\baselineskip}
\section{Mean occupation and pair coherence}\label{app:moments}

\par\needspace{6\baselineskip}
\subsection{Time evolution of the moments}
We denote the expectation value of an operator $A$ in the
unconditional state by $\langle A\rangle_t=\tr[A\rho(t)]$.
We write the pair coherence as
\begin{equation}
	\begin{aligned}
		\xi(t) &=\langle a^2\rangle_t \\
		&=X(t)+\ii Y(t).
	\end{aligned}
\end{equation}
For the thermal state of Sec.~III,
\begin{align}
	n(0)&=\neff,\\
	\xi(0)&=0.
\end{align}
The first moments obey homogeneous equations and remain zero for every $\theta$. Using $[a^2,a^{\dagger 2}]=4\hat n+2I$ in Eq.~\eqref{eq:lindblad-general} gives
\begin{align}
	\dot n&=-\ii\epsilon(\xi^*-\xi)-2\Gamma(1+n_1)n+2\Gamma n_2(n+1) \notag\\*
	&=-2\ga(n-\neff)-2\epsilon\,\operatorname{Im}\xi,\label{A:nevol}\\
	\dot \xi&=-2\ii\om\xi-\ii\epsilon(2n+1)-2\Gamma(1+n_1-n_2)\xi \notag\\*
	&=-2(\ga+\ii\om)\xi-\ii\epsilon(2n+1).\label{A:mevol}
\end{align}
The homogeneous part acts on $(n,X,Y)\trans$ through the matrix
\begin{equation}
	\MD=\begin{pmatrix}
		-2\ga&0&-2\epsilon\\
		0&-2\ga&2\om\\
		-2\epsilon&-2\om&-2\ga
	\end{pmatrix}.
	\label{A:M}
\end{equation}
For a mode proportional to $e^{-rt}$ the decay rate satisfies
\begin{equation}
	\begin{aligned}
		\det(r I+\MD) &=(r-2\ga)\big[(r-2\ga)^2-4(\epsilon^2-\om^2)\big] \\
		&=0.
	\end{aligned}
\end{equation}
The roots are $2\ga$ and the rates in Eqs.~\eqref{eq:relaxation} and~\eqref{eq:relaxation-fast}. In $\epsilon\dot X+\om\dot n$, the two terms proportional to $Y$ cancel. Thus
\begin{equation}
	(\partial_t+2\ga)(\epsilon X+\om(n-\neff))=0.
\end{equation}
The expression in parentheses vanishes initially and hence at all times. Eliminating $X$ with this identity and $Y$ with Eq.~\eqref{A:nevol} gives
\begin{align}
	(\partial_t+2\ga)^2(n-\neff)&=4\epsilon\om X+2\epsilon^2(2n+1) \notag\\*
	&=4(\epsilon^2-\om^2)(n-\neff)+2(2\neff+1)\epsilon^2,\\
	(\partial_t+\rs)(\partial_t+\rf)(n-\neff)&=2(2\neff+1)\epsilon^2.\label{A:occupationODE}
\end{align}
The initial derivatives are
\begin{align}
	\dot n(0)&=0,\\
	\ddot n(0)&=2(2\neff+1)\epsilon^2.
\end{align}
Differentiating Eq.~\eqref{A:occupationODE} and solving for $\dot n$ gives
\begin{equation}
	\begin{aligned}
		\dot n(t) &=2(2\neff+1)\epsilon^2\int_0^t e^{-\rf(t-u)}e^{-\rs u}\,\dd u \\
		&=\frac{2(2\neff+1)\epsilon^2}{\rf-\rs}(e^{-\rs t}-e^{-\rf t}).
	\end{aligned}
\end{equation}
For $r>0$, define
\begin{equation}
	\begin{aligned}
		q_r(t) &=\int_0^t e^{-r u}\,\dd u \\
		&=(1-e^{-r t})/r.
	\end{aligned}\label{A:qlambda}
\end{equation}
Integrating $\dot n$ and recovering $X$ and $Y$ from the preceding relations, we obtain
\begin{align}
	n(t)-\neff&=\frac{(2\neff+1)\epsilon^2}{2\sqrt{\epsilon^2-\om^2}}\,[q_{\rs}(t)-q_{\rf}(t)],\label{A:n}\\
	\xi(t)&=X(t)+\ii Y(t) \notag\\*
	&=-\frac{\om+\ii\ga}{\epsilon}\,[n(t)-\neff]-\frac{\ii\dot n(t)}{2\epsilon}.
	\label{A:xi}
\end{align}
Taking the long-time limit at fixed positive $\rs$ and using $\rs\rf=4(\ec^2-\epsilon^2)$ gives Eq.~\eqref{eq:steady-occupation}. At finite positive times, the inequality $e^{\rs t}\geq1+\rs t$ gives
\begin{equation}
	q_{\rs}(t)\geq t/(1+\rs t).
	\label{A:q-lower}
\end{equation}
Since $q_{\rf}(t)\leq1/\rf$,
\begin{equation}
	\begin{aligned}
		0 &\leq\frac{q_{\rf}(t)}{q_{\rs}(t)} \\
		&\leq \frac1{\rf t}+\frac{\rs}{\rf}.
	\end{aligned}
\end{equation}
Near criticality, where $\rs/\rf\ll1$, we consider times much longer than $\rf^{-1}$. At these times, the change in mean counting intensity in Eq.~\eqref{eq:output-rate} is therefore proportional to $q_{\rs}(t)$, as in Eq.~\eqref{eq:output-slow}.

\par\needspace{6\baselineskip}
\subsection{Response to the frequency shift at fixed drive strength}
When differentiating with respect to $\theta$, we hold the
drive strength $\epsilon$, the dissipation parameters
$\Gamma$, $n_1$, and $n_2$, the evolution time $t$, and
the initial state fixed.
Equations~\eqref{eq:relaxation} and~\eqref{eq:relaxation-fast}
then give
\begin{equation}
	\begin{aligned}
		\partial_\theta\rs &=-\partial_\theta\rf \\
		&=\frac{2\om}{\sqrt{\epsilon^2-\om^2}}.
	\end{aligned}
\end{equation}
Their opposite signs turn the difference of exponentials into a sum. Defining
\begin{equation}
	\begin{aligned}
		b_r(t) &=\int_0^t u e^{-r u}\,\dd u \\
		&=\frac{1-(1+r t)e^{-r t}}{r^2},
	\end{aligned}\label{A:blambda}
\end{equation}
we find
\begin{equation}
	\begin{aligned}
		\partial_\theta n(t)
		&=\partial_\theta\!\left[\neff+\frac{(2\neff+1)\epsilon^2}{2\sqrt{\epsilon^2-\om^2}}
		\int_0^t(e^{-\rs u}-e^{-\rf u})\,\dd u\right]\\
		&=\frac{(2\neff+1)\epsilon^2\om}{\epsilon^2-\om^2}
		\left[\frac{q_{\rs}(t)-q_{\rf}(t)}{2\sqrt{\epsilon^2-\om^2}}
		-b_{\rs}(t)-b_{\rf}(t)\right].\label{A:response}
	\end{aligned}
\end{equation}
For the pair coherence, Eq.~\eqref{A:xi} gives
\begin{equation}
	\begin{aligned}
		\partial_\theta \xi(t)
		&=\partial_\theta\!\left[-\frac{\om+\ii\ga}{\epsilon}
		(n(t)-\neff)-\frac{\ii}{2\epsilon}\dot n(t)\right]\\
		&=-\frac{n(t)-\neff}{\epsilon}
		-\frac{\om+\ii\ga}{\epsilon}\partial_\theta n(t)
		-\frac{\ii}{2\epsilon}\partial_\theta\dot n(t).
	\end{aligned}\label{A:mresponse}
\end{equation}
Differentiating Eq.~\eqref{A:response} in time gives
\begin{equation}
	\partial_\theta\dot n(t)=\frac{(2\neff+1)\epsilon^2\om}{\epsilon^2-\om^2}
	\left[\frac{e^{-\rs t}-e^{-\rf t}}{2\sqrt{\epsilon^2-\om^2}}-t(e^{-\rs t}+e^{-\rf t})\right].\label{A:ndotresponse}
\end{equation}
At fixed positive $\rs$, the long-time limits for both rates are
\begin{align}
	b_r(t)&\to1/r^2,\\
	te^{-rt}&\to0.
\end{align}
Thus
\begin{equation}
	\begin{aligned}
		\lim_{t\to\infty}\partial_\theta n(t) &=\partial_\theta n_{\ssv} \\
		&=\partial_\theta\!\left[\neff+\frac{(2\neff+1)\epsilon^2}{2(\om^2+\ga^2-\epsilon^2)}\right] \\
		&=-\frac{(2\neff+1)\epsilon^2\om}{(\ec^2-\epsilon^2)^2}.
	\end{aligned}\label{A:steadyresponse}
\end{equation}

\par\needspace{6\baselineskip}
\subsection{Near-critical expansion}
We approach criticality by increasing $\epsilon$ toward
$\ec$ at fixed $\om>0$, $\Gamma$, $n_1$, and $n_2$,
so that $s\to0^+$.
We use $\Gamma$ and $\Gamma^{-1}$ as units of frequency
and time in remainder estimates.
For $0<\rs\leq\ga$,
\begin{equation}
	\begin{aligned}
		\rf &=4\ga-\rs \\
		&\geq3\ga.
	\end{aligned}
\end{equation}
Substituting $\sqrt{\epsilon^2-\om^2}=\ga-\rs/2$ into Eqs.~\eqref{A:n} and~\eqref{A:response} gives
\begin{align}
	\frac{(2\neff+1)\epsilon^2}{2\sqrt{\epsilon^2-\om^2}}
	&=\frac{(2\neff+1)(\ec^2-\ga\rs+\rs^2/4)}{2\ga-\rs} \notag\\*
	&=\frac{(2\neff+1)\ec^2}{2\ga}+O(\rs),\\
	\frac{(2\neff+1)\epsilon^2\om}{\epsilon^2-\om^2}
	&=\frac{(2\neff+1)\om(\ec^2-\ga\rs+\rs^2/4)}{(\ga-\rs/2)^2} \notag\\*
	&=\frac{(2\neff+1)\ec^2\om}{\ga^2}+O(\rs).
\end{align}
The fast contributions satisfy
\begin{align}
	q_{\rf}(t)&\leq1/\rf,\\
	b_{\rf}(t)&\leq1/\rf^2.
\end{align}
We also have $\rs q_{\rs}\leq1$. Integration by parts gives
\begin{equation}
	\rs b_{\rs}(t)=q_{\rs}(t)-te^{-\rs t}.
\end{equation}
The coefficient corrections therefore contribute at most $O(1)$ and $O(q_{\rs}(t))$, respectively. Uniformly for $t\geq0$,
\begin{align}
	n(t)-\neff&=\frac{(2\neff+1)\ec^2}{2\ga}\,q_{\rs}(t)+O(1),\label{A:ns}\\
	\partial_\theta n(t)&=-\frac{(2\neff+1)\ec^2\om}{\ga^2} b_{\rs}(t)+O\big(1+q_{\rs}(t)\big).\label{A:dn}
\end{align}
Finally, rationalizing Eq.~\eqref{eq:relaxation} relates the slow rate to the operating point,
\begin{equation}
	\begin{aligned}
		\rs &=\frac{2(\ec^2-\epsilon^2)}{\ga+\sqrt{\epsilon^2-\om^2}} \\
		&=\frac{2(\ec-\om)(\ec+\epsilon)}{\ga+\sqrt{\epsilon^2-\om^2}}s \\
		&=\frac{2\ec(\ec-\om)}{\ga}s+O(s^2).
	\end{aligned}
\end{equation}

% ==================== Appendix B ====================
\par\needspace{9\baselineskip}
\section{Lower bound on the Fisher information of the measurement record}
\label{app:bounds}

\par\needspace{6\baselineskip}
\subsection{Construction of the counting statistic}
\label{B:statistic}

We assume that the frequency shift $\theta$ enters only the
Hamiltonian through $\om=\omega_0+\theta$.
The dissipation parameters $\Gamma$, $n_1$, and $n_2$ are independent
of $\theta$, and the effective damping rate
$\ga=\Gamma(1+n_1-n_2)$ is positive.
The initial state is the undriven thermal steady state with mean
occupation $\neff=n_2/(1+n_1-n_2)$.
In the stable regime $0<\om<\epsilon<\ec$, the parameter
$s=(\ec-\epsilon)/(\ec-\om)$ specifies the chosen operating point.
Once this choice fixes the drive strength $\epsilon$, we hold
$\epsilon$ fixed when differentiating with respect to $\theta$.

For the lower bound, we set $\eta_1=\eta_2=\eta$, with $0<\eta\leq1$.
For $T\geq\rf^{-1}$, we assign a weight $\rs$ to each detection
event and an additional weight $\rf$ to events in the final time
window of duration $\rf^{-1}$.
With $N_t=N_1(t)+N_2(t)$ and $\boldsymbol{1}$ denoting the indicator
function, the weight and the weighted total count are
\begin{align}
	w_T(t)&=\rs+\rf\,\boldsymbol{1}_{(T-\rf^{-1},T]}(t),
	\label{B:w}\\
	W_\eta&=\frac1\eta\int_0^T w_T(t)\,\dd N_t\notag\\
	&=\frac{\rs N_T+\rf(N_T-N_{T-\rf^{-1}})}{\eta}.
	\label{B:W}
\end{align}
The factor $1/\eta$ compensates for the reduction in the mean count
due to missed jumps.
To reduce the variance, we also use the channel labels.
For the mean counting intensities
$\bar\lambda_k^{(\eta)}(t)=\EE_\eta[\lambda_k(t)]$ in
Eq.~\eqref{eq:output-rate}, the dependence on $n(t)$ cancels in the
combination
\begin{equation}
	\begin{aligned}
		n_2\bar\lambda_1^{(\eta)}
		-(1+n_1)\bar\lambda_2^{(\eta)}
		&=2\eta\Gamma n_2(1+n_1)[n(t)-(n(t)+1)]\\
		&=-2\eta\Gamma n_2(1+n_1).
	\end{aligned}
	\label{B:intdiff}
\end{equation}
Integrating Eq.~\eqref{B:intdiff} from $0$ to $T$ gives the mean of
$n_2N_1(T)-(1+n_1)N_2(T)$.
We subtract this mean and multiply the result by $2\Gamma/\eta$
so that the centered difference of channel counts $J_\eta$ has
the same units as $W_\eta$.
For a real coefficient $b$, we thus obtain
\begin{align}
	J_\eta&=\frac{2\Gamma}{\eta}\big[n_2N_1(T)-(1+n_1)N_2(T)\big]+4\Gamma^2n_2(1+n_1)T,
	\label{B:J}\\
	Z_\eta&=W_\eta+bJ_\eta.
	\label{B:Z}
\end{align}
We determine $b$ and the values of $\rs$ and $\rf$ used in
the weight at the chosen operating point.
When differentiating with respect to $\theta$, we hold these values
and the observation time $T$ fixed.
This also fixes the boundaries of the final time window, so
$\partial_\theta Z_\eta=0$ for any given measurement record.

Since $\EE_\eta J_\eta=0$ for all $\theta$, the response
$\partial_\theta\EE_\eta Z_\eta$ is independent of $b$.
When $\var_\eta Z_\eta$ is finite and nonzero,
Eq.~\eqref{eq:lowerfinite}~\cite{Stein2014} gives
\begin{equation}
	\FI(T;s)\geq\frac{[\partial_\theta\EE_\eta W_\eta]^2}
	{\var_\eta W_\eta+2b\,\cov_\eta[W_\eta,J_\eta]+b^2\var_\eta J_\eta}.
	\label{B:bound}
\end{equation}
For $n_2>0$, we have $\var_\eta J_\eta>0$.
Setting $\partial_b\var_\eta Z_\eta=0$ gives
$b_*=-\cov_\eta[W_\eta,J_\eta]/\var_\eta J_\eta$.
Substitution into Eq.~\eqref{B:bound} gives the minimum variance
\begin{equation}
	\min_b\var_\eta Z_\eta
	=\var_\eta W_\eta-\frac{\cov_\eta[W_\eta,J_\eta]^2}{\var_\eta J_\eta}.
	\label{B:exact}
\end{equation}
For $n_2=0$, the gain channel is absent and $J_\eta=0$.
We then set $b_*=0$ and use $\var_\eta W_\eta$ as the denominator.

\par\needspace{6\baselineskip}
\subsection{Two-time count correlations}
\label{B:correlations}

For this calculation, we first allow the two detection efficiencies
to differ.
Substituting the conditional counting intensities
$\lambda_1(t)=2\eta_1\Gamma(1+n_1)n_{\mathrm c}^{(\eta)}(t)$ and
$\lambda_2(t)=2\eta_2\Gamma n_2[n_{\mathrm c}^{(\eta)}(t)+1]$
into Eq.~\eqref{eq:record-fi} and differentiating at fixed
measurement record gives Eq.~\eqref{eq:fi-two-channel-eta}.
To evaluate the lower bound, we need the count correlations
within each channel and between the two channels.

Each detection event belongs to a single channel.
The probability of two or more detection events in an interval
$\dd t$ is $o(\dd t)$, so
\begin{equation}
	\cov_\eta[\dd N_j(t),\dd N_k(t)]
	=\delta_{jk}\bar\lambda_k^{(\eta)}(t)\dd t+o(\dd t).
	\label{B:same}
\end{equation}
For $t>u$, let $k$ and $k'$ label the channels of the earlier and
later detection events, respectively.
We define the two-time count correlation by
\begin{equation}
	C_{k'k}^{(\eta)}(t,u)
	=\frac{\cov_\eta[\dd N_{k'}(t),\dd N_k(u)]}{\dd t\,\dd u}.
	\label{B:Cdef}
\end{equation}
Summing over all measurement records between $u$ and $t$ gives
the unconditional propagator
$e^{\ML(t-u)}$~\cite{Lax1963,Landi2024,Kansanen2025}.
Subtracting the product of the mean counting intensities gives
\begin{equation}
	\begin{aligned}
		C_{k'k}^{(\eta)}(t,u)
		&=\tr\!\left[
		\mathcal J_{k'}^{\obs} e^{\ML(t-u)}
		\mathcal J_k^{\obs}\rho(u)\right]
		-\bar\lambda_{k'}^{(\eta)}(t)
		\bar\lambda_k^{(\eta)}(u)\\
		&=\tr\!\left\{
		\mathcal J_{k'}^{\obs}e^{\ML(t-u)}
		[\mathcal J_k^{\obs}\rho(u)
		-\bar\lambda_k^{(\eta)}(u)\rho(u)]
		\right\}.
	\end{aligned}
	\label{B:subtracted}
\end{equation}
The operator in square brackets has zero trace.
The constant terms in Eqs.~\eqref{A:nevol} and~\eqref{A:mevol}
and in the counting intensity of the gain channel therefore
make no contribution.
The three moments evolve according to $e^{\MD(t-u)}$, with $\MD$
given by Eq.~\eqref{A:M}.

For the thermal initial state, the quadratic Hamiltonian and
linear jump operators keep the unconditional state $\rho(u)$
Gaussian with vanishing first moments~\cite{Barthel2022}.
Of the three pairings in the Wick expansion of the fourth
moments~\cite{Wick1950}, two remain after the subtraction in
Eq.~\eqref{B:subtracted}.
Writing $n=n(u)$ and $\xi=\xi(u)=X+\ii Y$ for the mean occupation
and pair coherence, we collect the contributions of these two
pairings in the column vector
\begin{equation}
	\bm v(m)=\big(m^2+|\xi|^2,\,2mX,\,2mY\big)\trans ,
	\qquad m=n\ \text{or}\ n+1 .
	\label{B:v}
\end{equation}
Applying Eq.~\eqref{B:subtracted} to an earlier event in the loss
channel and then to one in the gain channel gives, respectively,
\begin{align}
	C_{k'1}^{(\eta)}(t,u)
	&=2\eta_1\Gamma(1+n_1)\,\big(\partial_n\bar\lambda_{k'}^{(\eta)}\big)
	(1,0,0)e^{\MD(t-u)}\bm v(n),
	\label{B:loss}\\
	C_{k'2}^{(\eta)}(t,u)
	&=2\eta_2\Gamma n_2\,\big(\partial_n\bar\lambda_{k'}^{(\eta)}\big)
	(1,0,0)e^{\MD(t-u)}\bm v(n+1).
	\label{B:gain}
\end{align}
Here $\partial_n\bar\lambda_{k'}^{(\eta)}$ denotes the derivative
of $\bar\lambda_{k'}^{(\eta)}(t)$ with respect to $n(t)$ at the
later time $t$, whereas $n$ in $\bm v(n)$ and $\bm v(n+1)$
denotes $n(u)$.
Equation~\eqref{eq:output-rate} gives
$\partial_n\bar\lambda_1^{(\eta)}=2\eta_1\Gamma(1+n_1)$ and
$\partial_n\bar\lambda_2^{(\eta)}=2\eta_2\Gamma n_2$.
For equal detection efficiencies $\eta_1=\eta_2=\eta$, we have
$C_{k'k}^{(\eta)}=\eta^2 C_{k'k}^{(1)}$ for $t>u$ and
$\bar\lambda_k^{(\eta)}=\eta\bar\lambda_k^{(1)}$.

For perfect detection, summing Eqs.~\eqref{B:loss}
and~\eqref{B:gain} over both channel labels gives the two-time
correlation of the total count,
\begin{equation}
	\begin{aligned}
		C_{NN}^{(1)}(t,u)&=\sum_{k',k} C_{k'k}^{(1)}(t,u)\\
		&=4\Gamma^2(1+n_1+n_2)(1,0,0)e^{\MD(t-u)}
		\big[(1+n_1)\bm v(n)+n_2\bm v(n+1)\big].
	\end{aligned}
	\label{B:cnn}
\end{equation}
When the earlier event contributes to $J_\eta$, we combine the
two channels with the weights in Eq.~\eqref{B:J}.
Since $n^2-(n+1)^2=-2n-1$, the quadratic terms cancel, giving
\begin{equation}
	\begin{aligned}
		&\sum_{k'}\big[n_2 C_{k'1}^{(1)}(t,u)-(1+n_1) C_{k'2}^{(1)}(t,u)\big]\\
		&= -4\Gamma^2 n_2(1+n_1)(1+n_1+n_2)(1,0,0)e^{\MD(t-u)}
		(2n+1,2X,2Y)\trans .
	\end{aligned}
	\label{B:cnj}
\end{equation}
When the later event contributes to $J_\eta$, its channel weights
give $n_2\partial_n\bar\lambda_1^{(\eta)}
-(1+n_1)\partial_n\bar\lambda_2^{(\eta)}=0$.
This time ordering therefore makes no contribution.

\par\needspace{6\baselineskip}
\subsection{Response of the mean, variances, and covariance}
\label{B:moments}

We first calculate $\partial_\theta\EE_\eta W_\eta$.
With $\Delta=\sqrt{\epsilon^2-\om^2}$, integration of
Eqs.~\eqref{A:qlambda} and~\eqref{A:n} gives
\begin{align}
	B_r(x)&=\int_0^x q_r(t)\,\dd t=\frac{rx-1+e^{-rx}}{r^2},
	\label{B:B}\\
	\mathcal{N}(x)&=\int_0^x n(t)\,\dd t
	=\neff x+\frac{(2\neff+1)\epsilon^2}{2\Delta}\big[B_{\rs}(x)-B_{\rf}(x)\big].
	\label{B:N}
\end{align}
When taking $\partial_\theta$, we hold $\omega_0$, $\epsilon$,
$\Gamma$, $n_1$, $n_2$, the detection efficiencies, the evolution
time, and the initial state fixed.
The numerical weights in Eq.~\eqref{B:w} remain fixed.
The decay rates in Eq.~\eqref{B:N} depend on the mode frequency
and obey $\partial_\theta\rs=-\partial_\theta\rf=2\om/\Delta$.
Using $\partial_r B_r(x)=[b_r(x)-B_r(x)]/r$ from
Eqs.~\eqref{A:blambda} and~\eqref{B:B}, we obtain
\begin{equation}
	\partial_\theta\mathcal{N}(x)=\frac{(2\neff+1)\epsilon^2\om}{\Delta^2}
	\left[\frac{B_{\rs}(x)-B_{\rf}(x)}{2\Delta}
	-\sum_{r\in\{\rs,\rf\}}\frac{B_r(x)-b_r(x)}{r}\right].
	\label{B:dN}
\end{equation}
For perfect detection, the total mean counting intensity is
$\Lsum(t)=\bar\lambda_1^{(1)}(t)+\bar\lambda_2^{(1)}(t)
=2\Gamma[(1+n_1+n_2)n(t)+n_2]$.
Let $t_0=T-\rf^{-1}$ denote the start of the final time window.
Equations~\eqref{B:w} and~\eqref{B:W} then give
\begin{equation}
	\begin{aligned}
		\partial_\theta\EE_\eta W_\eta
		&=\int_0^T w_T(t)\partial_\theta\Lsum(t)\,\dd t\\
		&=2\Gamma(1+n_1+n_2)\int_0^T w_T(t)\,\partial_\theta n(t)\,\dd t\\
		&=2\Gamma(1+n_1+n_2)
		\left[\rs\partial_\theta\mathcal{N}(T)+\rf\big(\partial_\theta\mathcal{N}(T)-\partial_\theta\mathcal{N}(t_0)\big)\right]\\
		&=2\Gamma(1+n_1+n_2)
		\left[(\rs+\rf)\partial_\theta\mathcal{N}(T)-\rf\partial_\theta\mathcal{N}(t_0)\right].
	\end{aligned}
	\label{B:R}
\end{equation}

To calculate the variances and covariance, we expand the
correlations in Eqs.~\eqref{B:cnn} and~\eqref{B:cnj} in exponentials
of the time separation $t-u$ and the earlier time $u$.
The three decay rates of $\MD$ are $\rs$, $2\ga$, and $\rf$.
For $z=t-u$, the spectral decomposition gives
\begin{equation}
	(1,0,0)e^{\MD z}
	=\sum_\alpha e^{-\alpha z}(1,0,0)
	\prod_{r\ne\alpha}\frac{\MD+rI}{r-\alpha},
	\qquad \alpha,r\in\{\rs,2\ga,\rf\}.
	\label{B:prop}
\end{equation}
Equations~\eqref{A:n} and~\eqref{A:xi} give the moments at time $u$,
\begin{equation}
	\begin{aligned}
		n(u)&=\neff+\frac{(2\neff+1)\epsilon^2}{2\Delta}
		\left(\frac{1-e^{-\rs u}}{\rs}-\frac{1-e^{-\rf u}}{\rf}\right),\\
		\xi(u)&=-\frac{\om+\ii\ga}{\epsilon}[n(u)-\neff]
		-\frac{\ii(2\neff+1)\epsilon}{4\Delta}\big(e^{-\rs u}-e^{-\rf u}\big).
	\end{aligned}
	\label{B:xy}
\end{equation}
After substituting Eqs.~\eqref{B:prop} and~\eqref{B:xy} into
Eqs.~\eqref{B:cnn} and~\eqref{B:cnj}, we use
$[\,\cdot\,]_{\alpha\beta}$ to denote the coefficient of
$e^{-\alpha(t-u)-\beta u}$.
The quadratic terms in Eq.~\eqref{B:cnn} give
$\beta\in\{0,\rs,\rf,2\rs,\rs+\rf,2\rf\}$.
We combine coefficients with the same exponent.
Only $\beta=0,\rs,\rf$ occur in Eq.~\eqref{B:cnj}.

Both $\var_\eta W_\eta$ and $\cov_\eta[W_\eta,J_\eta]$ involve
the integral of each exponential over $0<u<t<x$.
Taking $q_0(x)=x$ and integrating first over $u$ and then over $t$
gives
\begin{equation}
	\begin{aligned}
		H_{\alpha\beta}(x)&=\int_0^x\!\dd t\int_0^t\!\dd u\,e^{-\alpha(t-u)-\beta u}\\
		&=\begin{cases}
			\displaystyle\int_0^x\frac{e^{-\beta t}-e^{-\alpha t}}{\alpha-\beta}\,\dd t
			=\frac{q_\beta(x)-q_\alpha(x)}{\alpha-\beta},&\alpha\ne\beta,\\[6pt]
			\displaystyle\int_0^x t e^{-\alpha t}\,\dd t=b_\alpha(x),&\alpha=\beta .
		\end{cases}
	\end{aligned}
	\label{B:H}
\end{equation}
In $\var_\eta W_\eta$, the contribution from a single detection event
carries a factor $1/\eta$ after normalization.
For distinct events, the factor $\eta^2$ in the two-time correlation
cancels the normalization factor $1/\eta^2$.
Combining the two time orderings and using Eqs.~\eqref{B:w}
and~\eqref{B:H}, we obtain
\begin{equation}
	\begin{aligned}
		\var_\eta W_\eta
		&=\frac1\eta\int_0^T w_T(t)^2\Lsum(t)\,\dd t
		+2\int_0^T\!\dd t\int_0^t\!\dd u\,w_T(t)w_T(u) C_{NN}^{(1)}(t,u)\\
		&=\frac{\rs^2}{\eta}\int_0^T\Lsum(t)\,\dd t
		+\frac{(2\rs+\rf)\rf}{\eta}\int_{t_0}^T\Lsum(t)\,\dd t\\
		&\quad+2\sum_{\alpha,\beta}[C_{NN}^{(1)}]_{\alpha\beta}
		\int_0^T\!\dd t\,w_T(t)\int_0^t\!\dd u\,w_T(u)e^{-\alpha(t-u)-\beta u}\\
		&=\frac{2\Gamma}{\eta}\Big\{\rs^2\big[(1+n_1+n_2)\mathcal{N}(T)+n_2T\big]\\
		&\qquad+(2\rs+\rf)\rf\big[(1+n_1+n_2)(\mathcal{N}(T)-\mathcal{N}(t_0))+n_2/\rf\big]\Big\}\\
		&\quad+2\sum_{\alpha,\beta}[C_{NN}^{(1)}]_{\alpha\beta}
		\Big\{\rs\big[(\rs+\rf)H_{\alpha\beta}(T)-\rf H_{\alpha\beta}(t_0)\big]\\
		&\qquad\qquad\qquad{}+\rf(\rs+\rf)e^{-\beta t_0}H_{\alpha\beta}(\rf^{-1})\Big\}.
	\end{aligned}
	\label{B:Wvar}
\end{equation}
The last term arises when the earlier event also falls in the
final time window.
In this case $t_0<u<t<T$, so $w_T(t)=\rs+\rf$.
Shifting both integration variables by $t_0$ reduces the upper
limit to $\rf^{-1}$ and gives the factor $e^{-\beta t_0}$.

For $\cov_\eta[W_\eta,J_\eta]$, Eq.~\eqref{B:intdiff} gives the
contribution from a single event.
For distinct events, only the ordering in which the earlier event
contributes to $J_\eta$ survives.
The time-dependent weight $w_T(t)$ therefore applies only to the
later event.
Equations~\eqref{B:cnj} and~\eqref{B:H} give
\begin{equation}
	\begin{aligned}
		\cov_\eta[W_\eta,J_\eta]
		&=-\frac{4\Gamma^2n_2(1+n_1)}{\eta}\int_0^T w_T(t)\,\dd t\\
		&\quad+2\Gamma\int_0^T\!\dd t\,w_T(t)\int_0^t\!\dd u
		\sum_{k'}\big[n_2 C_{k'1}^{(1)}(t,u)-(1+n_1)C_{k'2}^{(1)}(t,u)\big]\\
		&=-\frac{4\Gamma^2n_2(1+n_1)}{\eta}(1+\rs T)\\
		&\quad+2\Gamma\sum_{\alpha,\beta}
		\left[\sum_{k'}\big(n_2 C_{k'1}^{(1)}-(1+n_1)C_{k'2}^{(1)}\big)\right]_{\alpha\beta}\\
		&\qquad{}\times\big[(\rs+\rf)H_{\alpha\beta}(T)-\rf H_{\alpha\beta}(t_0)\big].
	\end{aligned}
	\label{B:cov}
\end{equation}
In $\var_\eta J_\eta$, all contributions from distinct events cancel.
Using Eqs.~\eqref{B:same} and~\eqref{eq:output-rate}, we find
\begin{equation}
	\begin{aligned}
		\var_\eta J_\eta
		&=\frac{4\Gamma^2}{\eta^2}\int_0^T\!\big[n_2^2\bar\lambda_1^{(\eta)}(t)+(1+n_1)^2\bar\lambda_2^{(\eta)}(t)\big]\,\dd t\\
		&=\frac{8\Gamma^3n_2(1+n_1)}{\eta}\int_0^T\big[(1+n_1+n_2)n(t)+1+n_1\big]\,\dd t\\
		&=\frac{8\Gamma^3n_2(1+n_1)}{\eta}\big[(1+n_1+n_2)\mathcal{N}(T)+(1+n_1)T\big].
	\end{aligned}
	\label{B:Jvar}
\end{equation}

\par\needspace{7\baselineskip}
\subsection{Explicit lower bound and near-critical expansion}
\label{B:critical}

Substituting Eqs.~\eqref{B:R} and~\eqref{B:exact} into
Eq.~\eqref{B:bound} gives the lower bound optimized over $b$
for $T\geq\rf^{-1}$,
\begin{equation}
	\lb(T;s)
	=\frac{4\Gamma^2(1+n_1+n_2)^2\big[(\rs+\rf)\partial_\theta\mathcal{N}(T)-\rf\partial_\theta\mathcal{N}(t_0)\big]^2}
	{\displaystyle\var_\eta W_\eta-\frac{\cov_\eta[W_\eta,J_\eta]^2}{\var_\eta J_\eta}} .
	\label{B:finite}
\end{equation}
The two variances and the covariance in the denominator are given
by Eqs.~\eqref{B:Wvar}--\eqref{B:Jvar}.
For $n_2=0$, the denominator reduces to $\var_\eta W_\eta$.

We approach criticality by increasing $\epsilon$ toward $\ec$
at fixed $\om>0$, $\Gamma$, $n_1$, and $n_2$, so that $s\to0^+$.
We take $0<\rs\leq\ga$ and retain the full dependence on $T/\tc$.
As in Appendix~\ref{app:moments}, we use $\Gamma$ and $\Gamma^{-1}$
as the units of frequency and time in the remainder estimates.

Equations~\eqref{A:ns} and~\eqref{B:xy} show that the growing
part of the moment vector lies along the slow mode of $\MD$,
\begin{equation}
	(n,X,Y)\trans=\frac{(2\neff+1)\ec^2}{2\ga}\,q_{\rs}(u)\vs+O(1),
	\qquad \vs=(1,-\om/\epsilon,-\Delta/\epsilon)\trans .
	\label{B:vs}
\end{equation}
Since $\MD\vs=-\rs\vs$ and the squares of the last two components
of $\vs$ sum to unity, the term proportional to $q_{\rs}(u)^2$
survives in Eq.~\eqref{B:cnn} and cancels in Eq.~\eqref{B:cnj}.
Using $\Gamma(1+n_1+n_2)=\ga(2\neff+1)$, we obtain
\begin{align}
	C_{NN}^{(1)}(t,u)&=\big[2(2\neff+1)^4\ec^4 q_{\rs}(u)^2+O(1+q_{\rs}(u))\big]e^{-\rs(t-u)},
	\label{B:slow}\\
	(1,0,0)e^{\MD(t-u)}(2n+1,2X,2Y)\trans
	&=\left[\frac{(2\neff+1)\ec^2}{\ga}q_{\rs}(u)+O(1)\right]e^{-\rs(t-u)} .
	\label{B:slowV}
\end{align}
The eigenvalues of $\MD$ are separated by at least $\ga$,
so the coefficients in Eq.~\eqref{B:prop} are uniformly bounded.
For unequal detection efficiencies, the leading term in
Eq.~\eqref{B:slow} acquires the factor
$[\eta_1(1+n_1)+\eta_2n_2]^2/(1+n_1+n_2)^2$.
Together with Eq.~\eqref{A:ns}, this gives
Eq.~\eqref{eq:count-correlation-slow} for $\rf u\gg1$.

As in linear estimation with correlated data~\cite{Vio2016,Heavens2000},
we choose the weights using both the response of the mean and
the count correlations.
For the weight in Eq.~\eqref{B:w}, the leading slow-mode contributions
to the response and variance of $W_\eta$ have the same time dependence.
To see this, we first integrate over the later time $t$,
\begin{equation}
	g_T(u)=\int_u^T w_T(t)e^{-\rs(t-u)}\,\dd t
	=\begin{cases}
		1+\big[(\rs+\rf)q_{\rs}(\rf^{-1})-1\big]e^{-\rs(t_0-u)},&u\leq t_0,\\
		(\rs+\rf)q_{\rs}(T-u),&t_0<u\leq T .
	\end{cases}
	\label{B:g}
\end{equation}
The additional weight in the final time window gives
$g_T(u)=1+O(\rs/\rf)$ for $u\leq t_0$.
Within the window, $0\leq g_T(u)\leq2$.
The identity $\partial_u q_{\rs}^2+2\rs q_{\rs}^2=2q_{\rs}$
and the initial condition $q_{\rs}(0)=0$ imply
\begin{equation*}
	q_{\rs}(u)^2e^{-\rs(t-u)}
	=2\int_0^u q_{\rs}(z)e^{-\rs(t-z)}e^{-\rs(u-z)}\,\dd z,\qquad u<t .
\end{equation*}
After interchanging the order of integration, we use symmetry
to extend the integration domain in $(t,u)$ to $[z,T]^2$.
Using the integral representation of $b_{\rs}(t)$, we obtain
\begin{equation}
	\begin{aligned}
		b_{\rs}(t)&=\int_0^t e^{-\rs(t-u)}q_{\rs}(u)\,\dd u,\\
		\int_0^T w_T(t)b_{\rs}(t)\,\dd t
		&=\int_0^T q_{\rs}(u)g_T(u)\,\dd u.
	\end{aligned}
	\label{B:match}
\end{equation}
\begin{equation}
	\int_0^T\!\dd t\int_0^t\!\dd u\,w_T(t)w_T(u)q_{\rs}(u)^2 e^{-\rs(t-u)}
	=\int_0^T q_{\rs}(u)g_T(u)^2\,\dd u.
	\label{B:g2}
\end{equation}
For $j=1,2$, we estimate the integrals in
Eqs.~\eqref{B:match} and~\eqref{B:g2} separately on the two
intervals in Eq.~\eqref{B:g}.
Using $\rs B_{\rs}(T)+q_{\rs}(T)=T$, we find
\begin{equation}
	\int_0^T q_{\rs}(u)g_T(u)^j\,\dd u
	=B_{\rs}(T)+O\!\left(\frac{\rs B_{\rs}(T)+q_{\rs}(T)}{\rf}\right)
	=B_{\rs}(T)+O(T/\rf).
	\label{B:gerr}
\end{equation}
Since $g_T(u)$ is bounded and
$\int_0^T w_T(t)q_{\rs}(t)\,\dd t\leq T$, the integrated
remainders in Eqs.~\eqref{A:dn}, \eqref{B:slow}, and~\eqref{B:slowV}
are all $O(T)$.
Substituting Eq.~\eqref{B:gerr} into Eq.~\eqref{B:R} and
Eqs.~\eqref{B:Wvar}--\eqref{B:Jvar} gives
\begin{align}
	\partial_\theta\EE_\eta W_\eta&=-\frac{2(2\neff+1)^2\ec^2\om}{\ga}\,B_{\rs}(T)+O(T),
	\label{B:R0}\\
	\var_\eta W_\eta&=\frac1\eta\int_0^T w_T(t)^2\Lsum(t)\,\dd t+4(2\neff+1)^4\ec^4 B_{\rs}(T)+O(T),
	\label{B:W0}\\
	\cov_\eta[W_\eta,J_\eta]&=-4\Gamma^2n_2(1+n_1)
	\left[\frac{1+\rs T}{\eta}+2(2\neff+1)^2\ec^2 B_{\rs}(T)\right]+O(T),
	\label{B:C0}\\
	\var_\eta J_\eta&=\frac{4\Gamma^2n_2(1+n_1)(2\neff+1)^2\ec^2}{\eta}B_{\rs}(T)+O(T/\eta).
	\label{B:J0}
\end{align}
By Eq.~\eqref{A:ns}, $\Lsum(t)\leq K[1+q_{\rs}(t)]$.
Applying this bound to the two integrals for a single event in
Eq.~\eqref{B:Wvar} and using $q_{\rs}(T)\geq1/(\rs+\rf)$ and
$\rs B_{\rs}(T)+q_{\rs}(T)=T$, we obtain
\begin{equation}
	\begin{aligned}
		\frac1\eta\int_0^T w_T(t)^2\Lsum(t)\,\dd t
		&\leq\frac{K}{\eta}\big\{\rs^2[T+B_{\rs}(T)]+(2\rs+\rf)[1+q_{\rs}(T)]\big\}\\
		&\leq\frac{K}{\eta}[\rs^2 B_{\rs}(T)+\rf q_{\rs}(T)] .
	\end{aligned}
	\label{B:Sbound}
\end{equation}
Here and below, $K$ depends only on the fixed model parameters
and may differ from one bound to the next.
For fixed $\eta>0$ and $n_2>0$, let $\rs/\rf\to0$ and $\rf T\to\infty$.
Then $B_{\rs}(T)\geq Tq_{\rs}(T)/2$ and
Eqs.~\eqref{B:C0} and~\eqref{B:J0} imply $b_*\to2\eta$.

At finite $T$, we take $b=2\eta$ as a trial value.
Using the relation between the channel rates and $\neff$,
we obtain
\begin{equation}
	\begin{gathered}
		4\Gamma^2 n_2(1+n_1)=\ga^2\big[(2\neff+1)^2-1\big],\\
		\begin{aligned}
			\var_\eta Z_\eta&=\var_\eta W_\eta+4\eta\,\cov_\eta[W_\eta,J_\eta]+4\eta^2\var_\eta J_\eta\\
			&=4(2\neff+1)^4\ec^2\big[\ec^2-\eta\ga^2(1-(2\neff+1)^{-2})\big]B_{\rs}(T)\\
			&\quad+\frac1\eta\int_0^T w_T(t)^2\Lsum(t)\,\dd t+O(T).
		\end{aligned}
	\end{gathered}
	\label{B:thermalidentity}
\end{equation}
To obtain $C_\eta$ in Eq.~\eqref{eq:CFI}, we square the coefficient
of $B_{\rs}(T)$ in Eq.~\eqref{B:R0} and divide by the corresponding
coefficient in Eq.~\eqref{B:thermalidentity}. This gives
\begin{equation}
	C_\eta=\frac{\om^2}{\ga^2}\frac{\ec^2}{\ec^2-\eta\ga^2[1-(2\neff+1)^{-2}]}.
	\label{B:Ceta}
\end{equation}
The variance for $b=2\eta$ is bounded below by the minimum in
Eq.~\eqref{B:exact}.
Completing the square and applying Eq.~\eqref{B:Sbound} to the
contribution from a single event gives
\begin{equation}
	\begin{aligned}
		\lb(T;s)&\geq\frac{[\partial_\theta\EE_\eta W_\eta]^2}{\var_\eta Z_\eta}\\
		&\geq-\frac{\ga C_\eta}{(2\neff+1)^2\ec^2\om}\partial_\theta\EE_\eta W_\eta
		-\left[\frac{\ga C_\eta}{2(2\neff+1)^2\ec^2\om}\right]^2\var_\eta Z_\eta\\
		&\geq C_\eta B_{\rs}(T)-K\!\left[T+\frac{\rs^2 B_{\rs}(T)+\rf q_{\rs}(T)}{\eta}\right].
	\end{aligned}
	\label{B:L}
\end{equation}
Equation~\eqref{B:Ceta} implies $C_\eta\geq\om^2/\ga^2>0$.
Dividing Eq.~\eqref{B:L} by $C_\eta B_{\rs}(T)$ gives
\begin{equation}
	\frac{\lb(T;s)}{C_\eta B_{\rs}(T)}
	\geq 1-K\left[\frac{T}{B_{\rs}(T)}
	+\frac1\eta\left(\rs^2+\frac{\rf q_{\rs}(T)}{B_{\rs}(T)}\right)\right].
	\label{B:scaled}
\end{equation}
Since $q_{\rs}(t)$ is concave and $q_{\rs}(0)=0$,
$B_{\rs}(T)\geq Tq_{\rs}(T)/2$.
Using $q_{\rs}(T)\geq T/(1+\rs T)$ from Eq.~\eqref{A:q-lower},
we obtain
\begin{equation}
	\frac{T}{B_{\rs}(T)}\leq\frac{2}{q_{\rs}(T)}
	\leq 2\left(\frac1T+\rs\right),
	\qquad
	\frac{\rf q_{\rs}(T)}{B_{\rs}(T)}\leq\frac{2\rf}{T}.
	\label{B:time-ratios}
\end{equation}
In the units of Appendix~\ref{app:moments}, $\rf$ is bounded
above and away from zero uniformly in $s$ because $3\ga\leq\rf<4\ga$.
Substituting Eq.~\eqref{B:time-ratios} into Eq.~\eqref{B:scaled}
and using $1/T\leq1/(\eta T)$ gives
\begin{equation*}
	\begin{aligned}
		\frac{T}{B_{\rs}(T)}+\frac1\eta\left(\rs^2+\frac{\rf q_{\rs}(T)}{B_{\rs}(T)}\right)
		&\leq 2\left(\frac1T+\rs\right)+\frac1\eta\left(\rs^2+\frac{2\rf}{T}\right)\\
		&\leq K\left[\frac{\rs}{\rf}+\frac{1}{\eta\rf T}+\frac{1}{\eta}\left(\frac{\rs}{\rf}\right)^2\right].
	\end{aligned}
\end{equation*}
Restoring units and setting $\rs=1/\tc$ in Eq.~\eqref{B:B},
we obtain the lower bound in Eq.~\eqref{eq:eta-weighted-lower-main}
for $T\geq\rf^{-1}$ and $0<\eta\leq1$,
\begin{equation}
	\begin{aligned}
		\lb(T;s)&\geq C_\eta\left[1-O\!\left(\frac{1}{\rf\tc}
		+\frac{1}{\eta\rf T}+\frac{1}{\eta(\rf\tc)^2}\right)\right]\\
		&\quad\times\tc^2\left(\frac{T}{\tc}-1+e^{-T/\tc}\right).
	\end{aligned}
	\label{B:rel-lower}
\end{equation}

We now take $T\to\infty$ at fixed $s>0$ and $\eta>0$ before
expanding near criticality.
In this limit, $B_{\rs}(T)/T\to1/\rs$ and the contribution of
the final time window to the variance per unit time vanishes.
Equations~\eqref{eq:steady-occupation} and~\eqref{B:Wvar} give
\begin{equation}
	\lim_{T\to\infty}\frac{1}{\eta T}\int_0^T w_T(t)^2\Lsum(t)\,\dd t
	=\frac{2\Gamma\rs^2}{\eta}\big[(1+n_1+n_2)n_{\ssv}+n_2\big]
	=\frac{(2\neff+1)^2\ec^2\rs}{\eta}+O(\rs^2/\eta).
	\label{B:rateS}
\end{equation}
For $n_2>0$, substituting Eqs.~\eqref{B:C0} and~\eqref{B:J0}
into Eq.~\eqref{B:exact} gives the minimum variance per unit time,
\begin{equation}
	\begin{aligned}
		\lim_{T\to\infty}\frac{\min_b\var_\eta Z_\eta}{T}
		&=\lim_{T\to\infty}\frac{\var_\eta W_\eta}{T}
		-\frac{16\eta\Gamma^2 n_2(1+n_1)(2\neff+1)^2\ec^2}{\rs}+O(1)+O(\rs^3/\eta)\\
		&=\frac{4(2\neff+1)^4\ec^2}{\rs}\big[\ec^2-\eta\ga^2(1-(2\neff+1)^{-2})\big]\\
		&\quad+\frac{(2\neff+1)^2\ec^2\rs}{\eta}+O(1)+O(\rs^2/\eta).
	\end{aligned}
	\label{B:optvar}
\end{equation}
For $n_2=0$, this result follows directly from Eq.~\eqref{B:W0}.
Dividing the square of the response per unit time by
Eq.~\eqref{B:optvar} and using $\tc=1/\rs$ gives
Eq.~\eqref{eq:eta-lower-coefficient},
\begin{equation}
	\lim_{T\to\infty}\frac{\lb(T;s)}{T}=
	\frac{\om^2}{\ga^2}
	\frac{\ec^2\tc}{\ec^2-\eta\ga^2[1-(2\neff+1)^{-2}]+1/[4\eta(2\neff+1)^2\tc^2]}
	\left[1+O\!\left(\frac{1}{\rf\tc}\right)\right].
	\label{B:long}
\end{equation}
For $\eta\ll1$, we equate $\ec^2$ and $1/[4\eta(2\neff+1)^2\tc^2]$
in the denominator of Eq.~\eqref{B:long}.
Using $\rs\propto s$, we obtain the characteristic detection
efficiency in Eq.~\eqref{eq:eta-c-scaling},
\begin{equation}
	\etac(s)\simeq\frac{1}{4(2\neff+1)^2(\om^2+\ga^2)\tc^2}\propto s^2 .
	\label{B:etac}
\end{equation}

% ==================== Appendix C ====================
\par\needspace{9\baselineskip}
\section{Upper bound on the Fisher information of the measurement record}\label{app:boundsgauge}

\par\needspace{6\baselineskip}
\subsection{Transformation of the branch states}
We evaluate Eq.~\eqref{eq:upperfinite} for a common detection efficiency $\eta$ in both channels. We choose a transformation that preserves each record probability density~\cite{Escher2011} and cancels cross terms between time steps. We vary the frequency shift from its value $\theta$ at the
chosen operating point to $\theta+\delta\theta$.
The derivative denoted by a prime in Sec.~II is then taken
with respect to $\delta\theta$ at $\delta\theta=0$, with all
transformation parameters held fixed.

For a branch state $|\widetilde\psi\rangle$ at the start of step $j$, apply the product rule to $\widetilde M_{\nu_j}|\widetilde\psi\rangle$. The transformed operators satisfy
\begin{equation}
	\sum_{\nu_j}\widetilde M_{\nu_j}^\dagger\widetilde M_{\nu_j}=I+O(\dd t^2).
\end{equation}
Summing over the branches of this step and using this identity gives
\begin{equation}
	\begin{aligned}
		\sum_{\nu_j}\|(\widetilde M_{\nu_j}|\widetilde\psi\rangle)'\|^2-\|\widetilde\psi'\|^2
		&=\sum_{\nu_j}\langle\widetilde\psi|(\widetilde M_{\nu_j}')^\dagger\widetilde M_{\nu_j}'|\widetilde\psi\rangle\\
		&\quad+2\operatorname{Re}\sum_{\nu_j}\langle\widetilde\psi'|\widetilde M_{\nu_j}^\dagger\widetilde M_{\nu_j}'|\widetilde\psi\rangle+O(\dd t^2).\label{C:step}
	\end{aligned}
\end{equation}
We define $\alpha_\eta$ from the first term per unit time and require the cross term to vanish for each branch,
\begin{align}
	\alpha_\eta&=\lim_{\dd t\to0}\frac1{\dd t}\sum_{\nu_j}
	(\widetilde M_{\nu_j}')^\dagger\widetilde M_{\nu_j}',\label{C:alpha}\\
	0&=\lim_{\dd t\to0}\frac1{\ii\dd t}\sum_{\nu_j}\widetilde M_{\nu_j}^\dagger\widetilde M_{\nu_j}'.\label{C:beta}
\end{align}
Let $\hat G$ be a Hermitian operator, and let
$g,h_0,h_1,h_2,h$ be real parameters.
We set $V_{\delta\theta}=\exp(\ii\delta\theta\,g\hat G)$.
Using the single-step operators of Sec.~II, we transform
the no-jump and observed-jump branches as
\begin{align}
	\widetilde M_0
	&=e^{-\ii\delta\theta h_0\dd t}
	V_{\delta\theta} M_0(\theta+\delta\theta)
	V_{\delta\theta}^\dagger,
	\label{C:no}\\
	\widetilde M_k^{\obs}
	&=e^{-\ii\delta\theta h_k}
	V_{\delta\theta} M_k^{\obs}
	V_{\delta\theta}^\dagger.
	\label{C:obs}
\end{align}
The record does not distinguish the two missed channels,
so we can mix them unitarily,
\begin{equation}
	\begin{pmatrix}
		\widetilde M_1^{\miss}\\
		\widetilde M_2^{\miss}
	\end{pmatrix}
	=\exp\!\left[-\ii\delta\theta
	\begin{pmatrix}
		h_1&\ii h\\
		-\ii h&h_2
	\end{pmatrix}\right]
	\begin{pmatrix}
		V_{\delta\theta} M_1^{\miss}V_{\delta\theta}^\dagger\\
		V_{\delta\theta} M_2^{\miss}V_{\delta\theta}^\dagger
	\end{pmatrix}.
	\label{C:miss}
\end{equation}
We also transform a $\theta$-independent initial purification to
$e^{-\ii\delta\theta\langle g\hat G\rangle_0}
(V_{\delta\theta}\otimes I_{\mathrm A})|\Psi_0\rangle$,
where $I_{\mathrm A}$ is the identity on the auxiliary system.
Adjacent factors $V_{\delta\theta}^\dagger V_{\delta\theta}$
cancel.
The remaining phases, final unitary, and mixing in
Eq.~\eqref{C:miss} preserve the sum of squared norms
at fixed record.

Only the Hamiltonian in the original operators depends on $\theta$, with $\partial_\theta H_\theta=\hat n$. Differentiating the two unitary factors produces a commutator, and differentiating the mixing matrix couples the missed channels,
\begin{align}
	\widetilde M_0'&=-\ii h_0M_0\,\dd t-\ii\hat n\,\dd t+\ii[g\hat G,M_0] \notag\\*
	&=-\ii(\hat n+h_0I)\dd t+\ii[g\hat G,M_0]+O(\dd t^2),\label{C:Mzero}\\
	(\widetilde M_k^{\obs})'&=\sqrt{\eta\,\dd t}\big(\ii[g\hat G,L_k]-\ii h_k L_k\big) \notag\\*
	&\equiv\sqrt{\eta\,\dd t}\,\hat D_k,\label{C:Mobs}\\
	\begin{pmatrix}(\widetilde M_1^{\miss})'\\(\widetilde M_2^{\miss})'\end{pmatrix}
	&=\sqrt{(1-\eta)\dd t}\left[\begin{pmatrix}\ii[g\hat G,L_1]\\\ii[g\hat G,L_2]\end{pmatrix}
	-\ii\begin{pmatrix}h_1&\ii h\\-\ii h&h_2\end{pmatrix}\begin{pmatrix}L_1\\L_2\end{pmatrix}\right] \notag\\*
	&=\sqrt{(1-\eta)\dd t}\begin{pmatrix}\hat D_1+hL_2\\\hat D_2-hL_1\end{pmatrix}.\label{C:Mmiss}
\end{align}
In Eq.~\eqref{C:beta} the commutators sum to
\begin{equation}
	\begin{aligned}
		\sum_{\nu_j} M_{\nu_j}^\dagger[g\hat G,M_{\nu_j}] &=\sum_{\nu_j}M_{\nu_j}^\dagger g\hat G M_{\nu_j}-g\hat G+O(\dd t^2) \\
		&=\ML^\dagger(g\hat G)\dd t+O(\dd t^2).
	\end{aligned}
\end{equation}
Here $\ML^\dagger$ is the adjoint of the Lindblad generator
$\ML$ in Eq.~\eqref{eq:lindblad-general}.
The phase terms have weights $\eta$ and $1-\eta$ that sum to one. Only the mixing term retains the factor $1-\eta$, giving
\begin{equation}
	-\hat n+\ML^\dagger(g\hat G)-h_0 I-\sum_{k=1}^2 h_kL_k^\dagger L_k
	-\ii(1-\eta)h(L_1^\dagger L_2-L_2^\dagger L_1)=0 .
	\label{C:condition}
\end{equation}
Since $\widetilde M_0'=O(\dd t)$, its squared norm makes no contribution to Eq.~\eqref{C:alpha}. The jump terms give
\begin{equation}
	\begin{aligned}
		\alpha_\eta={}&\eta\sum_k\hat D_k^\dagger \hat D_k
		+(1-\eta)(\hat D_1+hL_2)^\dagger(\hat D_1+hL_2)\\
		&+(1-\eta)(\hat D_2-hL_1)^\dagger(\hat D_2-hL_1).
	\end{aligned}\label{C:alphaexp}
\end{equation}
The derivative of the transformed purification is $\ii[(g\hat G-\langle g\hat G\rangle_0 I)\otimes I_{\mathrm A}]|\Psi_0\rangle$. Its squared norm is the initial variance. Summing Eq.~\eqref{C:step} over histories recovers the
unconditional state at the chosen operating point. Thus Eq.~\eqref{eq:upperfinite} becomes
\begin{equation}
	\begin{aligned}
		\FI(T;s) &\leq\ub(T;s) \\
		&=4g^2\var_{\rho(0)}(\hat G)+4\int_0^T\tr[\alpha_\eta\rho(t)]\,\dd t .
	\end{aligned}\label{C:upper}
\end{equation}

\par\needspace{6\baselineskip}
\subsection{Second moments of the rotated quadratures}
A quadratic $g\hat G$ keeps the jump derivatives linear in the quadratures
\begin{align}
	\hat q&=\frac{a+a^\dagger}{\sqrt{2}},\\
	\hat p&=\frac{a-a^\dagger}{\ii\sqrt{2}}.
\end{align}
To isolate the growing second moment, we rotate the
quadratures at the chosen operating point,
\begin{equation}
	(\hat x,\hat y)\trans=R(\hat q,\hat p)\trans,
\end{equation}
with
\begin{equation}
	R=\frac1{\sqrt{2\epsilon}}\begin{pmatrix}
		\sqrt{\epsilon-\om}&-\sqrt{\epsilon+\om}\\
		\sqrt{\epsilon+\om}&\sqrt{\epsilon-\om}
	\end{pmatrix}.
	\label{C:rot}
\end{equation}
The rotation preserves $[\hat x,\hat y]=\ii$ and brings the drift matrix to triangular form,
\begin{equation}
	R\begin{pmatrix}-\ga&\om-\epsilon\\-\om-\epsilon&-\ga\end{pmatrix}R\trans
	=\begin{pmatrix}-\rs/2&2\om\\0&-\rf/2\end{pmatrix}.
\end{equation}
For quadratic operators we also need the dissipative contribution in
\begin{equation}
	\ML^\dagger(AB)=(\ML^\dagger A)B+A(\ML^\dagger B)
	+\sum_k[L_k^\dagger,A][B,L_k].
\end{equation}
The commutator products give equal diffusion in $\hat x$ and $\hat y$ and cancel for the symmetrized product. Thus
\begin{align}
	\ML^\dagger \hat x^2&=-\rs \hat x^2+2\om(\hat x\hat y+\hat y\hat x)+\ga(2\neff+1) I,\label{C:xx}\\
	\ML^\dagger(\hat x\hat y+\hat y\hat x)&=-2\ga(\hat x\hat y+\hat y\hat x)+4\om \hat y^2,\label{C:xy}\\
	\ML^\dagger \hat y^2&=-\rf \hat y^2+\ga(2\neff+1) I.
	\label{C:yy}
\end{align}
With the thermal initial conditions, the last two equations yield
\begin{align}
	\langle\hat y^2\rangle_t&=\tfrac{2\neff+1}{2}e^{-\rf t}+\ga(2\neff+1) q_{\rf}(t),\label{C:Ysol}\\
	\frac{\langle\hat x\hat y+\hat y\hat x\rangle_t}{2}&=2\om\int_0^t e^{-2\ga(t-u)}\langle\hat y^2\rangle_u\,\dd u.\label{C:Hsol}
\end{align}
Since $\rf$ and $2\ga$ stay bounded away from zero, both moments are uniformly bounded. By Eq.~\eqref{A:ns}, the only growing second moment in this basis is
\begin{equation}
	\begin{aligned}
		\langle\hat x^2\rangle_t &=2n(t)+1-\langle\hat y^2\rangle_t \\
		&=\frac{(2\neff+1)\ec^2}{\ga}\,q_{\rs}(t)+O(1).
	\end{aligned}
\end{equation}

\par\needspace{6\baselineskip}
\subsection{Generator and jump phases}
Rephasing the jumps at the chosen operating point leaves
their superoperators unchanged. In the rotated basis we use
\begin{align}
	L_1&=\sqrt{\Gamma(1+n_1)}(\hat x+\ii\hat y),\\
	L_2&=\sqrt{\Gamma n_2}(\hat x-\ii\hat y).
\end{align}
The products $L_k^\dagger L_k$ have equal coefficients of $\hat x^2$ and $\hat y^2$, while
\begin{equation}
	L_1^\dagger L_2-L_2^\dagger L_1=-2\ii\Gamma\sqrt{n_2(1+n_1)}(\hat x\hat y+\hat y\hat x).
\end{equation}
In the quadratic generator $g\hat G$, we write the coefficients
of $\hat x^2$ and $\hat x\hat y+\hat y\hat x$ as $g/2$ and
$\ell/2$, respectively, with $\ell$ real.
For these two terms, Eqs.~\eqref{C:xx} and~\eqref{C:xy} give
\begin{equation}
	\begin{aligned}
		&\ML^\dagger\!\left[\frac{g}{2}\hat x^2+\frac{\ell}{2}(\hat x\hat y+\hat y\hat x)\right]\\
		&\quad=-\frac{\rs g}{2}\hat x^2+(\om g-\ga\ell)(\hat x\hat y+\hat y\hat x)
		+2\om\ell\,\hat y^2+\frac{\ga(2\neff+1)g}{2}I.
	\end{aligned}\label{C:Ginitial}
\end{equation}
Equation~\eqref{C:condition} requires the coefficient of $\hat y^2$ to equal that of $\hat x^2$ in $\ML^\dagger(g\hat G)$. By Eq.~\eqref{C:yy} the missing coefficient in $g\hat G$ is $(-\rs g/2-2\om\ell)/(-\rf)$, so
\begin{equation}
	g\hat G=\frac12\left[g\hat x^2+\ell(\hat x\hat y+\hat y\hat x)+\frac{\rs g+4\om\ell}{\rf}\hat y^2\right].
	\label{C:G}
\end{equation}
Matching the $\hat x^2$, mixed, and constant terms in Eq.~\eqref{C:condition}, respectively, gives
\begin{align}
	2\Gamma[(1+n_1)h_1+n_2 h_2]&=-1-\rs g,\label{C:xcoef}\\
	\ga\ell+2(1-\eta)\Gamma\sqrt{n_2(1+n_1)}\,h&=\om g,\label{C:constraint}\\
	h_0&=\tfrac12\ga(2\neff+1)\left(g+\frac{\rs g+4\om\ell}{\rf}\right)-\tfrac12\rs g-2\Gamma n_2 h_2 .
\end{align}
To extract the coefficient of $\hat x^2$ in $\alpha_\eta$, we use
\begin{align}
	\ii[g\hat G,\hat x]&=\ell\hat x+\frac{\rs g+4\om\ell}{\rf}\hat y,\\
	\ii[g\hat G,\hat y]&=-g\hat x-\ell\hat y.
\end{align}
After removing the real prefactors of $L_1,L_2$, the coefficients of $\hat x$ in $\hat D_1,\hat D_2$ are $\ell+\ii(-g-h_1)$ and $\ell+\ii(g-h_2)$. Equation~\eqref{C:xcoef} fixes the weighted sum of their imaginary parts,
\begin{equation}
	(1+n_1)(-g-h_1)+n_2(g-h_2)
	=\frac{1-(2\ga-\rs)g}{2\Gamma}.
\end{equation}
By Cauchy--Schwarz the weighted sum of squares is minimized when the imaginary parts coincide. We set
\begin{equation}
	\begin{aligned}
		-g-h_1 &=g-h_2 \\
		&=\frac{1-(2\ga-\rs)g}{2\ga(2\neff+1)}.
	\end{aligned}
\end{equation}
This choice also applies when $n_2=0$, in which case the second channel carries zero weight. The coefficient vector is now proportional to $(\sqrt{1+n_1},\sqrt{n_2})\trans$. The mixing term adds $\sqrt\Gamma h(\sqrt{n_2},-\sqrt{1+n_1})\trans$ in the missed branches. Orthogonality removes the term linear in $h$, leaving the coefficient $\Gamma(1+n_1+n_2)[(g+h_1)^2+\ell^2+(1-\eta)h^2]$ of $\hat x^2$ in Eq.~\eqref{C:alphaexp}.

\par\needspace{6\baselineskip}
\subsection{Minimization of the slow-mode contribution}
In the thermal state,
\begin{align}
	\langle\hat x^2\rangle_0&=\langle\hat y^2\rangle_0 \notag\\*
	&=(2\neff+1)/2,\\
	\langle\hat x\hat y\rangle_0&=\ii/2.
\end{align}
Subtracting the disconnected pairing in Wick's expansion of Eq.~\eqref{C:G} gives
\begin{equation}
	\begin{aligned}
		g^2\var_{\rho(0)}(\hat G)
		&=\langle(g\hat G)^2\rangle_0-\langle g\hat G\rangle_0^2\\
		&=\frac{(2\neff+1)^2}{8}\left[g^2+2\ell^2+\frac{(\rs g+4\om\ell)^2}{\rf^2}\right]
		-\frac14\left[\frac{g(\rs g+4\om\ell)}{\rf}-\ell^2\right].\label{C:v0}
	\end{aligned}
\end{equation}
For bounded transformation parameters and $T\geq\rf^{-1}$, this term and the integrated bounded moments contribute at most $O(T)$. Using Eq.~\eqref{B:B} to integrate $\langle\hat x^2\rangle_t$ in Eq.~\eqref{C:upper} gives
\begin{equation}
	\ub(T;s)=4(2\neff+1)^2\ec^2 B_{\rs}(T)\left[\frac{[1-(2\ga-\rs)g]^2}{4\ga^2(2\neff+1)^2}+\ell^2+(1-\eta)h^2\right]+O(T).
	\label{C:slow}
\end{equation}
At fixed $g$, Cauchy--Schwarz applied to Eq.~\eqref{C:constraint} gives
\begin{equation}
	\om^2g^2\leq[\ell^2+(1-\eta)h^2][\ga^2+4(1-\eta)\Gamma^2 n_2(1+n_1)].
\end{equation}
The minimizing choice makes $(\ell,\sqrt{1-\eta}\,h)$ parallel to $(\ga,2\Gamma\sqrt{(1-\eta)n_2(1+n_1)})$,
\begin{equation}
	(\ell_*,h_*)=\frac{\om g}{\ga^2+4(1-\eta)\Gamma^2 n_2(1+n_1)}
	\left(\ga,2\Gamma\sqrt{n_2(1+n_1)}\right).
\end{equation}
For $\eta=1$, $h$ is immaterial and can be set to zero. We keep Eq.~\eqref{C:constraint} exact. In Eq.~\eqref{C:slow}, replacing $2\ga-\rs$ by $2\ga$ changes the bound by $O(\rs B_{\rs}(T))=O(T)$ for bounded $g$. Using Eq.~\eqref{B:thermalidentity} yields
\begin{equation}
	\left.\ub(T;s)\right|_{\ell=\ell_*,\,h=h_*}=\frac{\ec^2}{\ga^2}\left[(1-2\ga g)^2+\frac{4\om^2g^2}{1-\eta+\eta(2\neff+1)^{-2}}\right]B_{\rs}(T)+O(T).
	\label{C:quad}
\end{equation}
The quadratic in brackets is minimized at
\begin{equation}
	g_*=\frac{\ga(1-\eta+\eta(2\neff+1)^{-2})}
	{2[\om^2+\ga^2(1-\eta+\eta(2\neff+1)^{-2})]}.
\end{equation}
For fixed finite $\neff$, the denominator $1-\eta+\eta(2\neff+1)^{-2}$ is bounded below by the positive constant $(2\neff+1)^{-2}$. The chosen parameters are therefore uniformly bounded. Substitution gives
\begin{equation}
	\begin{aligned}
		\ub(T;s)&=\frac{\om^2}{\ga^2}
		\frac{\om^2+\ga^2}{\om^2+\ga^2-\eta\ga^2[1-(2\neff+1)^{-2}]}\,B_{\rs}(T)+O(T)\\
		&=C_\eta B_{\rs}(T)+O(T).
	\end{aligned}\label{C:U}
\end{equation}
Within this family of transformations the minimum coefficient agrees with Eq.~\eqref{B:Ceta}.

% ==================== Appendix D ====================
\par\needspace{9\baselineskip}
\section{Finite-time corrections and saturation of the critical metrological gain}\label{app:boundsasymptotic}

\par\needspace{6\baselineskip}
\subsection{Finite-time error bounds}
\label{D:finite-time}

We take $0<\rs\leq\ga$, $\tc=1/\rs$, and $T\geq\rf^{-1}$.
The bounds below hold for $0<\eta\leq1$.

To obtain the relative correction to the upper bound in
Eq.~\eqref{eq:eta-upper-main}, we divide the $O(T)$ remainder in
Eq.~\eqref{C:U} by $C_\eta B_{\rs}(T)$.
The first bound in Eq.~\eqref{B:time-ratios}, together with
$C_\eta\geq\om^2/\ga^2$ and $3\ga\leq\rf<4\ga$, gives a relative
correction of order $1/(\rf T)+1/(\rf\tc)$.
Combining this upper bound with the lower bound in
Eq.~\eqref{B:rel-lower} and using $1/(\rf T)\leq1/(\eta\rf T)$
gives
\begin{equation}
	\left|\frac{\FI(T;s)}{C_\eta B_{\rs}(T)}-1\right|
	\leq K\left[\frac{1}{\rf\tc}+\frac{1}{\eta\rf T}
	+\frac{1}{\eta(\rf\tc)^2}\right].
	\label{D:any}
\end{equation}
Here $K$ is independent of $s$, $T$, and $\eta$.
For fixed $\eta>0$, we absorb the efficiency factors into
$K_\eta$. Since $\rs/\rf\leq1/3$, the last term in brackets
is then bounded by a constant times $1/(\rf\tc)$.
Using Eq.~\eqref{B:B}, we obtain the relative error bound for
Eq.~\eqref{eq:slow-frec},
\begin{equation}
	\left|\frac{\FI(T;s)}
	{C_\eta\tc^2(T/\tc-1+e^{-T/\tc})}-1\right|
	\leq K_\eta\left(\frac{1}{\rf T}+\frac{1}{\rf\tc}\right).
	\label{D:E25}
\end{equation}
Both terms on the right vanish in the joint limit
$\rf T,\rf\tc\to\infty$, with no restriction on $T/\tc$.
At fixed $T$, the first term remains nonzero.
At fixed $s>0$, the second term remains nonzero.

For $T\leq\tc$, we use $1-e^{-\rs u}\leq\rs u$ to bound the
additional error in replacing $B_{\rs}(T)$ by $T^2/2$,
\begin{equation}
	\begin{aligned}
		0 &\leq1-\frac{2B_{\rs}(T)}{T^2} \\
		&=\frac2{T^2}\int_0^T(T-u)(1-e^{-\rs u})\,\dd u \\
		&\leq\frac{2\rs}{T^2}\int_0^T(T-u)u\,\dd u \\
		&=\frac{T}{3\tc}.
	\end{aligned}
	\label{D:middle}
\end{equation}
For $T\geq\tc$, the corresponding error in replacing
$B_{\rs}(T)$ by $\tc T$ satisfies
\begin{equation}
	\begin{aligned}
		1-\frac{B_{\rs}(T)}{\tc T} &=\frac{(1-e^{-T/\tc})\tc}{T} \\
		&\leq\frac{\tc}{T}.
	\end{aligned}
\end{equation}
Both $2B_{\rs}(T)/T^2$ and $B_{\rs}(T)/(\tc T)$ lie between
zero and one.
We can therefore add the corresponding error to the right-hand
side of Eq.~\eqref{D:E25}.
For $T\leq\tc$, the relative error in
Eq.~\eqref{eq:time-middle} satisfies
\begin{equation}
	\left|\frac{\FI(T;s)}{C_\eta T^2/2}-1\right|\leq\frac{2K_\eta}{\rf T}+\frac{T}{3\tc}.
	\label{D:E26}
\end{equation}
For $T\geq\tc$, the relative error in
Eq.~\eqref{eq:time-long} satisfies
\begin{equation}
	\left|\frac{\FI(T;s)}{C_\eta\tc T}-1\right|\leq\frac{2K_\eta}{\rf\tc}+\frac{\tc}{T}.
	\label{D:E27}
\end{equation}

\par\needspace{6\baselineskip}
\subsection{Efficiency dependence of the long-time growth rate}
When $\eta$ decreases with $s$, Eq.~\eqref{B:etac} makes the last correction in Eq.~\eqref{D:any} proportional to $\etac(s)/\eta$. Thus $\eta\gg\etac(s)$ suppresses the last correction. The time-dependent correction is small for $\eta\rf T\gg1$ and disappears when we take the long-time limit first at each fixed $s,\eta$.

For $\etac(s)\ll\eta\ll1$ we expand the long-time ratio in Eq.~\eqref{eq:eta-long-ratio-main} at fixed effective temperature,
\begin{equation}
	\begin{aligned}
		\frac{C_\eta}{C_1}
		&=\frac{\om^2+\ga^2(2\neff+1)^{-2}}{\ec^2}
		\left[1-\frac{\eta\ga^2(1-(2\neff+1)^{-2})}{\ec^2}\right]^{-1}\\
		&=\frac{\om^2+\ga^2(2\neff+1)^{-2}}{\ec^2}
		\left[1+\frac{\eta\ga^2(1-(2\neff+1)^{-2})}{\ec^2}+O(\eta^2)\right].
	\end{aligned}\label{D:ratio}
\end{equation}
The first factor gives the plateau height relative to the growth rate at perfect detection. At fixed $\om$ and $\ga$, $(2\neff+1)^{-2}=1-4\neff+O(\neff^2)$ at low temperature and is $O(\neff^{-2})$ at high temperature. These substitutions in the full ratio give Eq.~\eqref{eq:eta-temperature-limits}. The linear correction in Eq.~\eqref{D:ratio} vanishes as $\neff\to0$ and persists at nonzero temperature.

For $\eta\ll\etac(s)$, we instead factor $1/[4\eta(2\neff+1)^2\tc^2]$ out of the denominator in Eq.~\eqref{B:long}. The remaining denominator is $1+O(\eta/\etac(s))$, which gives
\begin{equation}
	\lim_{T\to\infty}\frac{\lb(T;s)}{T}
	=4(2\neff+1)^2\frac{\om^2}{\ga^2}\ec^2\eta\tc^3
	\left[1+O\!\left(\frac{\eta}{\etac(s)}+\frac1{\rf\tc}\right)\right].\label{D:low}
\end{equation}
This establishes Eq.~\eqref{eq:eta-low-bound-main} for the lower bound. The bounds have different leading terms in this window, so the scaling in Eq.~\eqref{eq:low-efficiency-scaling} relies on the numerical evidence in Fig.~\ref{fig:eta-collapse}(c).

% ==================== Appendix E ====================
\par\needspace{9\baselineskip}
\section{Comparison with the optimized single-time measurement protocol}\label{app:comparison}

\par\needspace{6\baselineskip}
\subsection{Quantum Fisher information of the final state}
For a single trial of duration $t$, the final state is Gaussian with vanishing first moments for every $\theta$. In the fixed $(\hat q,\hat p)$ basis its quantum Fisher information is~\cite{Alushi2024,Pinel2013}
\begin{equation}
	F_Q(t)=\frac{\tr[(\bm V(t)^{-1}\partial_\theta\bm V(t))^2]}{2(1+\mathcal P(t)^2)}
	+\frac{2(\partial_\theta\mathcal P(t))^2}{1-\mathcal P(t)^4}.
	\label{E:gauss}
\end{equation}
The covariance matrix and purity follow from Appendix~\ref{app:moments},
\begin{align}
	\bm V(t)&=\begin{pmatrix}n(t)+\tfrac12+X(t)&Y(t)\\
		Y(t)&n(t)+\tfrac12-X(t)\end{pmatrix},\label{E:V}\\
	\mathcal P(t)&=\left(2\sqrt{\det\bm V(t)}\right)^{-1}.
\end{align}
To check the purity term for an initial vacuum state, we use Eqs.~\eqref{A:nevol} and~\eqref{A:mevol}. The drive terms cancel in
\begin{equation}
	\begin{aligned}
		\partial_t\det\bm V &=\partial_t[(n+1/2)^2-|\xi|^2] \\
		&=(2n+1)\dot n-2\operatorname{Re}(\xi^*\dot \xi) \\
		&=-4\ga\det\bm V+\ga(2\neff+1)(2n+1).
	\end{aligned}
\end{equation}
Integration gives
\begin{equation}
	\det\bm V(t)-\tfrac14
	=\tfrac{(2\neff+1)^2-1}{4}e^{-4\ga t}
	+\ga\int_0^t e^{-4\ga(t-u)}[(2\neff+1)(2n(u)+1)-1]\,\dd u .
\end{equation}
By Eq.~\eqref{A:n}, the occupation exceeds $\neff$ at all positive times. The purity therefore satisfies $\mathcal P(t)<1$ at these times even for an initial vacuum state. The initial state is independent of $\theta$, so $F_Q(0)=0$.

The eigenvalues of $\bm V$ are
\begin{equation}
	v_\pm=n+1/2\pm|\xi|.
\end{equation}
Write $\xi=|\xi|e^{2\ii\phi}$ and let $O$ rotate the $\hat q$ axis through $\phi$ onto the $v_+$ axis. At fixed $\epsilon$ and $t$,
\begin{equation}
	\begin{aligned}
		O\trans(\partial_\theta\bm V)O
		&=O\trans\partial_\theta\big[O\operatorname{diag}(v_+,v_-)O\trans\big]O\\
		&=\operatorname{diag}(\partial_\theta v_+,\partial_\theta v_-)
		+[O\trans(\partial_\theta O),\operatorname{diag}(v_+,v_-)]\\
		&=\begin{pmatrix}\partial_\theta v_+&(v_+-v_-)\partial_\theta\phi\\
			(v_+-v_-)\partial_\theta\phi&\partial_\theta v_-\end{pmatrix}.
	\end{aligned}
\end{equation}
The off-diagonal product enters the trace twice, giving
\begin{equation}
	\tr[(\bm V(t)^{-1}\partial_\theta\bm V(t))^2]
	=\sum_{\sigma=\pm}(\partial_\theta\ln v_\sigma(t))^2
	+2\frac{(v_+(t)-v_-(t))^2}{v_+(t)v_-(t)}(\partial_\theta\phi(t))^2 .
	\label{E:trace}
\end{equation}
At positive times, $X<0$ by Eq.~\eqref{A:xi}. Differentiating the modulus and phase of $\xi$ and the purity gives
\begin{align}
	\partial_\theta v_\pm&=\partial_\theta(n+1/2\pm|\xi|) \notag\\*
	&=\partial_\theta n\pm\frac{\operatorname{Re}(\xi^*\partial_\theta \xi)}{|\xi|},\\
	\partial_\theta\phi&=\tfrac12\partial_\theta\arg\xi \notag\\*
	&=\frac{\operatorname{Im}(\xi^*\partial_\theta\xi)}{2|\xi|^2},\\
	\partial_\theta\mathcal P&=\partial_\theta\frac{1}{2\sqrt{v_+v_-}} \notag\\*
	&=-\frac{\mathcal P}{2}\left(\partial_\theta\ln v_++\partial_\theta\ln v_-\right).\label{E:purresponse}
\end{align}
Equations~\eqref{A:response} and~\eqref{A:mresponse} supply the two moment derivatives.

\par\needspace{6\baselineskip}
\subsection{Near-critical form of the quantum Fisher information}
The function $q_{\rs}(t)$ diverges in the joint limit in which $\rs/\rf$ tends to zero and $\rf t$ tends to infinity. The two representations of $b_{\rs}$ in Eqs.~\eqref{A:blambda} and~\eqref{B:match} give
\begin{equation}
	\begin{aligned}
		\frac{q_{\rs}(t)^2}{2} &=\int_0^t q_{\rs}(u)e^{-\rs u}\,\dd u \\
		&\leq b_{\rs}(t) \\
		&=\int_0^t e^{-\rs(t-u)}q_{\rs}(u)\,\dd u \\
		&\leq q_{\rs}(t)^2.
	\end{aligned}
\end{equation}
To control the cancellation in $\partial_\theta v_-$ we use the rotated quadratures of Eq.~\eqref{C:rot}, now rotating separately at each $\theta$. The thermal initial covariance is rotation invariant. Since $\rf$ stays bounded away from zero, differentiating Eqs.~\eqref{C:Ysol} and~\eqref{C:Hsol} gives
\begin{equation}
	\begin{aligned}
		\partial_\theta\langle\hat y^2\rangle_t
		&=\partial_\theta\left[\frac{2\neff+1}{2}e^{-\rf t}
		+\ga(2\neff+1)\int_0^t e^{-\rf u}\,\dd u\right]\\
		&=-\big(\partial_\theta\rf\big)
		\left[\frac{2\neff+1}{2}t e^{-\rf t}+\ga(2\neff+1) b_{\rf}(t)\right] \\
		&=O(1).
	\end{aligned}
\end{equation}
\begin{equation}
	\begin{aligned}
		\partial_\theta\frac{\langle\hat x\hat y+\hat y\hat x\rangle_t}{2}
		&=\partial_\theta\left[2\om\int_0^t e^{-2\ga(t-u)}\langle\hat y^2\rangle_u\,\dd u\right]\\
		&=2\int_0^t e^{-2\ga(t-u)}
		\left[\langle\hat y^2\rangle_u+\om\partial_\theta\langle\hat y^2\rangle_u\right]\dd u \\
		&=O(1).
	\end{aligned}
\end{equation}
By Eqs.~\eqref{A:ns} and~\eqref{A:dn}, $\langle\hat x^2\rangle_t=2n+1-\langle\hat y^2\rangle_t$ grows as $q_{\rs}(t)$ and its derivative is $O(q_{\rs}(t)^2)$. The characteristic equation gives
\begin{equation}
	\begin{aligned}
		\langle\hat y^2\rangle_t-v_- &=
		\frac{\langle\hat x\hat y+\hat y\hat x\rangle_t^2}{4(\langle\hat x^2\rangle_t-v_-)} \\
		&=O(1/q_{\rs}(t)).
	\end{aligned}\label{E:small}
\end{equation}
Here $0<v_-\leq\langle\hat y^2\rangle_t$, so the denominator grows as $q_{\rs}(t)$ and $v_-$ approaches $(2\neff+1)/4$. Multiplying Eq.~\eqref{E:small} by its denominator and differentiating gives
\begin{equation}
	\begin{aligned}
		(2n(t)+1-2v_-)\partial_\theta v_-
		&=(\langle\hat y^2\rangle_t-v_-)\,\partial_\theta\langle\hat x^2\rangle_t
		+(\langle\hat x^2\rangle_t-v_-)\,\partial_\theta\langle\hat y^2\rangle_t\\
		&\quad-\tfrac12\langle\hat x\hat y+\hat y\hat x\rangle_t\,\partial_\theta\langle\hat x\hat y+\hat y\hat x\rangle_t\\
		&=O(q_{\rs}(t)).
	\end{aligned}
\end{equation}
The coefficient on the left grows as $q_{\rs}(t)$, so $\partial_\theta v_-=O(1)$. To recover $\phi$ in the fixed basis, subtract the rotation angle of $R$,
\begin{equation}
	\alpha=\tfrac12\arccos(-\om/\epsilon).
\end{equation}
On a continuous branch,
\begin{equation}
	\begin{aligned}
		\partial_\theta\phi
		&=\partial_\theta\!\left[\frac12\arctan
		\frac{\langle\hat x\hat y+\hat y\hat x\rangle_t}{\langle\hat x^2-\hat y^2\rangle_t}-\alpha\right]\\
		&=\frac{\langle\hat x^2-\hat y^2\rangle_t\,\partial_\theta\langle\hat x\hat y+\hat y\hat x\rangle_t
			-\langle\hat x\hat y+\hat y\hat x\rangle_t\,\partial_\theta\langle\hat x^2-\hat y^2\rangle_t}
		{2\big[\langle\hat x^2-\hat y^2\rangle_t^2+\langle\hat x\hat y+\hat y\hat x\rangle_t^2\big]}
		-\frac1{2\sqrt{\epsilon^2-\om^2}} \\
		&=O(1).
	\end{aligned}
\end{equation}
Only the logarithmic derivative of the larger eigenvalue $v_{\mathrm s}=v_+$ grows. Using the sum of the eigenvalues, $2n+1$, gives
\begin{equation}
	\begin{aligned}
		\partial_\theta\ln v_{\mathrm s}(t)
		&=\frac{2\partial_\theta n-\partial_\theta v_-}{2n+1-v_-}\\
		&=\frac{-2(2\neff+1)\ec^2\om\,b_{\rs}(t)/\ga^2+O(q_{\rs}(t))}{(2\neff+1)\ec^2 q_{\rs}(t)/\ga+O(1)}\\
		&=-\frac{2\om}{\ga}\frac{b_{\rs}(t)}{q_{\rs}(t)}+O(1).
	\end{aligned}\label{E:log}
\end{equation}
The angle term in Eq.~\eqref{E:trace} is $O(q_{\rs}(t))$. From the purity and Eq.~\eqref{E:purresponse} we obtain
\begin{align}
	\mathcal P^2&=1/(4v_+v_-) \notag\\*
	&=O(1/q_{\rs}(t)),\\
	(\partial_\theta\mathcal P)^2&=O(q_{\rs}(t)).
\end{align}
Both purity corrections in Eq.~\eqref{E:gauss} are therefore of this order. Substitution yields
\begin{equation}
	\begin{aligned}
		F_Q(t)
		&=\frac{2\om^2}{\ga^2}\left[\frac{b_{\rs}(t)}{q_{\rs}(t)}\right]^2+O(q_{\rs}(t))\\
		&=\frac{2\om^2}{\ga^2}
		\left[\frac{1-(1+\rs t)e^{-\rs t}}{\rs(1-e^{-\rs t})}\right]^2+O(q_{\rs}(t))\\
		&=\frac{2\om^2}{\ga^2}\tc^2\left(1-\frac{t/\tc}{e^{t/\tc}-1}\right)^2+O(q_{\rs}(t)).
	\end{aligned}\label{E:FQ}
\end{equation}
The bounds on $b_{\rs}$ above and $q_{\rs}(t)\geq t/(1+\rs t)$ give a relative correction $O(1/(\rf t)+\rs/\rf)$ to Eq.~\eqref{eq:single-round-qfi}.

\par\needspace{6\baselineskip}
\subsection{Optimal evolution time per trial}
The maximum in Eq.~\eqref{eq:qfi_total_max} also includes short trials. Let $U_\theta(u)$ describe the system and environment with total Hamiltonian $H_{\rm tot}$. Since only the system frequency depends on $\theta$, the terms containing $H_{\rm tot}\partial_\theta U_\theta$ cancel in
\begin{equation}
	\begin{aligned}
		\partial_u[\ii U_\theta^\dagger\partial_\theta U_\theta]
		&=-U_\theta^\dagger H_{\rm tot}\partial_\theta U_\theta
		+U_\theta^\dagger\partial_\theta(H_{\rm tot}U_\theta)\\
		&=U_\theta^\dagger(\partial_\theta H_{\rm tot})U_\theta \\
		&=U_\theta^\dagger(\hat n\otimes I)U_\theta \\
		&\equiv\hat n(u).
	\end{aligned}
\end{equation}
Since $U_\theta(0)=I$, the local generator is $\int_0^t\hat n(u)\,\dd u$. Monotonicity under partial trace~\cite{Escher2011} and Cauchy--Schwarz applied to the centered generator in a purification of the initial state give
\begin{equation}
	\begin{aligned}
		F_Q(t) &\leq4\var\!\left(\int_0^t\hat n(u)\,\dd u\right) \\
		&\leq4t\int_0^t\var_{\rho(u)}\hat n\,\dd u .
	\end{aligned}\label{E:short}
\end{equation}
Wick's theorem gives
\begin{equation}
	\var_{\rho(u)}\hat n=n(u)[n(u)+1]+|\xi(u)|^2.
\end{equation}
For bounded $\rf t$, the inequality $q_{\rs}(u)\leq u\leq t$ keeps this variance bounded. Equation~\eqref{E:short} then gives
\begin{equation}
	F_Q(t)/t=O(t).
\end{equation}
For $\rf^{-1}\ll t\ll\tc$, Eq.~\eqref{E:FQ} gives
\begin{equation}
	F_Q(t)/t\simeq\om^2t/(2\ga^2).
\end{equation}
This rate can grow without bound as $T,\tc\to\infty$, excluding bounded trial times from the asymptotic optimum.

Since $q_{\rs}(t)\leq t$, the error in $F_Q(t)/t$ from Eq.~\eqref{E:FQ} is $O(1)$. Together with the short-time bound, this limits the error in the maximum to $O(1)$. Setting $x=t/\tc$ gives
\begin{equation}
	\begin{aligned}
		F_{Q,\mathrm{tot}}^{\max}(T)
		&=T\max_{0<t\leq T}\frac{F_Q(t)}{t}\\
		&=\frac{2\om^2}{\ga^2}\tc T
		\max_{0<x\leq T/\tc}\frac1x\left(1-\frac{x}{e^x-1}\right)^2+O(T).
	\end{aligned}\label{E:optreturn}
\end{equation}
Differentiating the function to be maximized gives
\begin{equation}
	\begin{aligned}
		\frac{\dd}{\dd x}\left[\frac1x\left(1-\frac{x}{e^x-1}\right)^2\right]
		&=\frac{1-x/(e^x-1)}{x^2}
		\left[\frac{2x[(x-1)e^x+1]}{(e^x-1)^2}-\left(1-\frac{x}{e^x-1}\right)\right].
	\end{aligned}
\end{equation}
For $x>0$ the prefactor is positive. Multiplying the bracket by the positive factor $(e^x-1)^2e^{-x}$ gives a function $p$ with the same sign as the derivative,
\begin{align}
	p(x)&=2x^2-x+2-2\cosh x+xe^{-x},\\
	\frac{\dd^3p}{\dd x^3}&=e^{-x}(4-x-e^{2x}).
\end{align}
At the origin $p$, $p'$, and $p''$ vanish. Since $4-x-e^{2x}$ decreases strictly from $3$ to $-\infty$, $p'''$ changes sign once. Each of $p''$, $p'$, and $p$ in turn first increases and then decreases to $-\infty$, with one positive zero. Bisection of $p$ on $[2.4,2.5]$ and substitution into Eq.~\eqref{eq:qfi-optimal-coefficient} give
\begin{align}
	x_*&\simeq2.48113,\\
	c_*&\simeq0.241148.
\end{align}
The optimal duration to this order is $\min\{T,x_*\tc\}$.

\par\needspace{6\baselineskip}
\subsection{Time dependence of the information ratio}
At fixed positive $\eta$ in the joint limit of Eq.~\eqref{D:E25}, we insert the optimal duration into Eq.~\eqref{E:optreturn}. Writing $x=T/\tc$ for the scaled total time gives
\begin{equation}
	\frac{\FI(T;s)}{F_{Q,\mathrm{tot}}^{\max}(T)}\simeq\frac{\ga^2 C_\eta}{2\om^2}
	\begin{cases}
		\dfrac{x-1+e^{-x}}{[1-x/(e^x-1)]^2},&0<x\leq x_*,\\[5pt]
		\dfrac{x-1+e^{-x}}{c_*x},&x\geq x_*.
	\end{cases}\label{E:ratio}
\end{equation}
The two expressions agree at $x_*$. In the first interval, using $(1-e^{-x})^2=2e^{-x}(\cosh x-1)$ gives
\begin{equation}
	\begin{aligned}
		\frac{\dd}{\dd x}\frac{x-1+e^{-x}}{[1-x/(e^x-1)]^2}
		&=\frac{(1-e^{-x})[1-x/(e^x-1)]-2(x-1+e^{-x})\dfrac{(x-1)e^x+1}{(e^x-1)^2}}{[1-x/(e^x-1)]^3}\\
		&=\frac{2e^{-x}(1-e^{-x})}{[1-(1+x)e^{-x}]^3}
		\big\{(\cosh x-1)[1-(1+x)e^{-x}]-(x-1+e^{-x})^2\big\}.
	\end{aligned}
\end{equation}
The prefactor is positive. Applying Cauchy--Schwarz to $e^{\pm(x-u)/2}$ with weight $(1-e^{-u})\,\dd u$ shows that the braces are also positive,
\begin{equation}
	\begin{aligned}
		(x-1+e^{-x})^2&<\left[\int_0^x(1-e^{-u})e^{x-u}\,\dd u\right]
		\left[\int_0^x(1-e^{-u})e^{-(x-u)}\,\dd u\right]\\
		&=(\cosh x-1)[1-(1+x)e^{-x}].
	\end{aligned}\label{E:monotone}
\end{equation}
The inequality is strict because the two functions are not proportional for $x>0$. In the second interval,
\begin{equation}
	\begin{aligned}
		\frac{\dd}{\dd x}\frac{x-1+e^{-x}}{c_*x} &=\frac{1-(1+x)e^{-x}}{c_*x^2} \\
		&>0.
	\end{aligned}\label{E:timeDerivative}
\end{equation}
\par\needspace{7\baselineskip}
Thus the near-critical ratio increases with $T/\tc$. As $x$ tends to zero, the first time factor satisfies
\begin{equation}
	\frac{x^2/2+O(x^3)}{[x/2+O(x^2)]^2}\to2.
\end{equation} The second tends to $1/c_*$ as $x\to\infty$. These limits give Eq.~\eqref{eq:comparison-bound}. By Eq.~\eqref{D:any} the long-time result extends to decreasing $\eta$ provided it stays well above $\etac(s)$ and $\eta\rf T\gg1$.

By Eq.~\eqref{eq:CFI} the common prefactor in Eq.~\eqref{eq:comparison-bound} is
\begin{equation}
	\frac{\ga^2 C_\eta}{\om^2}
	=\frac{1}{1-\eta\ga^2(1-(2\neff+1)^{-2})/\ec^2}.
\end{equation}
Since $1-(2\neff+1)^{-2}$ increases from zero, the prefactor at fixed $\om,\ga$ increases with effective temperature for any positive detection efficiency and with detection efficiency at nonzero effective temperature. At $\neff=0$ it equals one.
\par
\endgroup
	\twocolumngrid

\end{document}